%% file: foo.tex
\documentclass[aps,prl,twocolumn,showpacs,preprintnumbers,amsmath,amssymb,nofootinbib,superscriptaddress]{revtex4-2}
\usepackage{physics}
\usepackage{graphicx}			
\usepackage{placeins}
\usepackage{amssymb}
\usepackage{amsmath}
\usepackage[dvipsnames]{xcolor}
\usepackage{verbatim}
\usepackage{rotating}
\usepackage{comment}
\usepackage{graphicx}
\usepackage{amsfonts}
\usepackage{dcolumn}
\usepackage{longtable}
\usepackage[caption=false]{subfig}
\usepackage{soul}
\usepackage{mathrsfs}
\usepackage{enumitem} 
\usepackage{tabularx}
\usepackage{subfig}
\usepackage{natbib}
\usepackage[colorlinks]{hyperref}
\usepackage{bm}
\usepackage{svg} 
\usepackage{soul}   
\definecolor{LinkColor}{rgb}{0, 0, 0.75}
\definecolor{CiteColor}{rgb}{0.75, 0, 0}
\definecolor{UrlColor}{rgb}{0, 0, 0.75}
\hypersetup{linkcolor=CiteColor}
\hypersetup{citecolor=CiteColor}
\hypersetup{urlcolor=CiteColor}

\newcommand{\EMlink}[1]{\hyperref[em:start]{#1}}

\begin{document} 

%
\input{macro}
\title{Spatial projection of Kerr quasinormal modes from numerical data}
\newcommand{\KCL}{King's  College  London,  Strand,  London  WC2R  2LS,  United Kingdom}
\newcommand{\ITPLeuven}{Institute for Theoretical Physics, KU Leuven, Celestijnenlaan 200D, 3001 Leuven, Belgium}
\newcommand{\LGILeuven}{Leuven Gravity Institute, KU Leuven, Celestijnenlaan 200D, 3001 Leuven, Belgium}
\author{Lionel London}
      \email{lionel.london@kcl.ac.uk}
      \affiliation{\KCL} 
\author{Stef J. B. Husken}
      \email{stef.husken@kuleuven.be}
      \affiliation{\KCL} 
      \affiliation{\ITPLeuven}
      \affiliation{\LGILeuven}
\author{Davina Nwachukwu} 
      \affiliation{\KCL} 
\author{Melize Ferrus} 
      \affiliation{\KCL} 
\author{Michelle Foucoin} 
      \affiliation{\KCL} 
\begin{abstract}
Merging black holes ring down in quasinormal modes (QNMs), whose amplitudes support tests of gravity; yet, in simulations, amplitude estimation remains complicated by overfitting.
We show how to project QNMs from a single spatial slice using dual QNMs regularized by a finite basis, yielding one amplitude per QNM without a fitting window.
Our method recovers fundamental, retrograde and overtone amplitudes from noisy test data, and reveals the unconventional QNMs.
It paves the way for routine QNM extraction in numerical relativity, and so for sharper ringdown models and tests for new physics.
\end{abstract}
\date{\today}
\maketitle
\ipar{Introduction}
A key approach in the search for new physics with \gw{s} (GWs) is the analysis of \bh{} \qnm{s} resulting from \bbh{} mergers~\cite{Berti:2009kk,Berti:2025hly,Giesler:2019uxc,LIGOScientific:2025wao}.
\par In this effort, information about fundamental physics flows from single \bh{} perturbation theory, to the estimation of \qnm{} excitations from simulations of \bbh{} mergers, and finally to GW signal models, parameter estimation and tests of \gr{}~\cite{Teukolsky:1973ha,Leaver:1986gd,Berti:2006:ExFacs,London:2014cma,Giesler:2019uxc,MaganaZertuche:2021syq,Cook:2020otn,London:2018gaq,Garcia-Quiros:2020qpx,Hamilton:2021pkf,Pompili:2023tna,Carullo:2019flw,Ghosh:2017gfp,LIGOScientific:2021sio}.
While \gw{} perturbation theory provides an increasingly complete description of \bbh{} merger-ringdown~\cite{Kuchler:2025hwx,Kuchler:2024esj,Pound:2021qin}, the estimation of \qnm{} excitations from generic-configuration, fully nonlinear simulations remains a challenge -- particularly for \bbh{} systems with non-quasicircular orbits, spin precession, environmental effects, and significant amounts of numerical noise~\cite{Bourg:2026clj,Weller:2026wjh,Scheel:2025jct,Ficarra:2026cej,Ferguson:2023vta,Hamilton:2023qkv}.
In these cases, fitting and filtering methods are complicated, respectively, by overfitting and similar-frequency physical effects~\cite{London:2014cma,Cotesta:2022pci,Baibhav:2023clw,Nee:2023osy,Ma:2023vvr,Giesler:2024hcr,Weller:2026wjh,Bourg:2026clj}.
{While \qnm{} orthogonality has been suggested as an alternative, formulations to date rely on the use of a complex-valued radial coordinate, thus making \qnm{} orthogonality inaccessible to numerical evolutions of \bh{} systems~\cite{Leung:PhysRevA.49.3057,Green:2022htq,London:2023aeo,Minucci:2026dgo}.}
\par In this \textit{Letter}, we show how each \qnm{'s} amplitude may be read off from a snapshot of the field on a single time slice, much as spherical-harmonic multipoles are read off from \nr{} data, by projection onto dual \qnm{s}.
To do so, we {present a new} formulation of the Kerr \qnm{} problem, and show that \qnm{} orthogonality can be realized on the physical domain of numerical simulations~\cite{Green:2022htq,Ma:2024qcv,London:2023aeo,Leaver:1986JMP,Ripley:2022ypi,PanossoMacedo:2019npm,Assaad:2025nbv}. 
We (\textit{i}) identify a $2\times2$ basis freedom in the first-order-reduced \tk{} equation that, for one choice, unifies existing notions of \qnm{} orthogonality, and, for another choice, yields a regular, frequency-independent scalar product on the physical domain.
For both choices, the \qnm{s'} orthogonal duals diverge on the physical domain, and so must be regularized before use with numerical data.
For the first choice, this may be done with a double-sided Gaussian convergence factor, as we show in \sm{}.
For the second, we develop what we call \textit{finite-basis regularization}, where any finite truncation of the \qnm{} sum allows (\textit{ii}) each \qnm{} to be associated with a single basis function (\textit{i.e.} isomorphic equivalence), and (\textit{iii}) the definition of a \qnm{} projection operator, with the truncation size acting as the regulator.
\par \nr{} simulations typically use the orthogonality and completeness of the spin-weighted spherical harmonics to represent their GW output~\cite{NP66,Goldberg:1966uu,Boyle:2016tjj,Thorne:1980,Ruiz:2007yx,Boyle:2019kee,Scheel:2025jct,Healy:2022wdn,Ficarra:2026cej,Ferguson:2023vta,Hamilton:2023qkv,Foucart:2018lhe,Gonzalez:2025xba,Dyer:2024}.
Our results generalize this: when a single coordinate gauge can be defined on the \bh{} exterior, our \qnm{} projection outputs multipole moments, \textit{one} for each \qnm{}, that reveal the physical \qnm{} response when it dominates~\cite{Besson2025,London:2021P2,Berti:2025hly,Besson:2026aog}.%
\par Closest to our approach is Ref.~\cite{Zhu:2023mzv}, which extracted Kerr \qnm{} amplitudes from the \qnm{} spatial functions and their time derivatives on a single hyperboloidal slice. 
Though described as fitting, its pseudoinverse implicitly constructs a kind of dual set.
Here, we present a first explicit derivation of the \qnm{s'} hyperboloidal dual functions.
We then construct the duals from a scalar product with a regular weight, and show that truncation of the \qnm{} sum enables practical applications.
\par We begin in Boyer-Lindquist coordinates, $(t,r,\theta,\phi)$, and henceforth use $c=G=M=1$~\cite{BoyerLindquist:1967}. 
While gravitational perturbations (having spin weight $|s|=2$) are our primary interest, our formalism applies to any spin-weighted field with $|s|\leq 2$~\cite{Teukolsky:1973ha,Press:1973zz}. 
\begin{figure*}[htb]
      \begin{tabular}{cc}
            \begin{tabular}{c}
                  \includegraphics[width=0.46\textwidth]{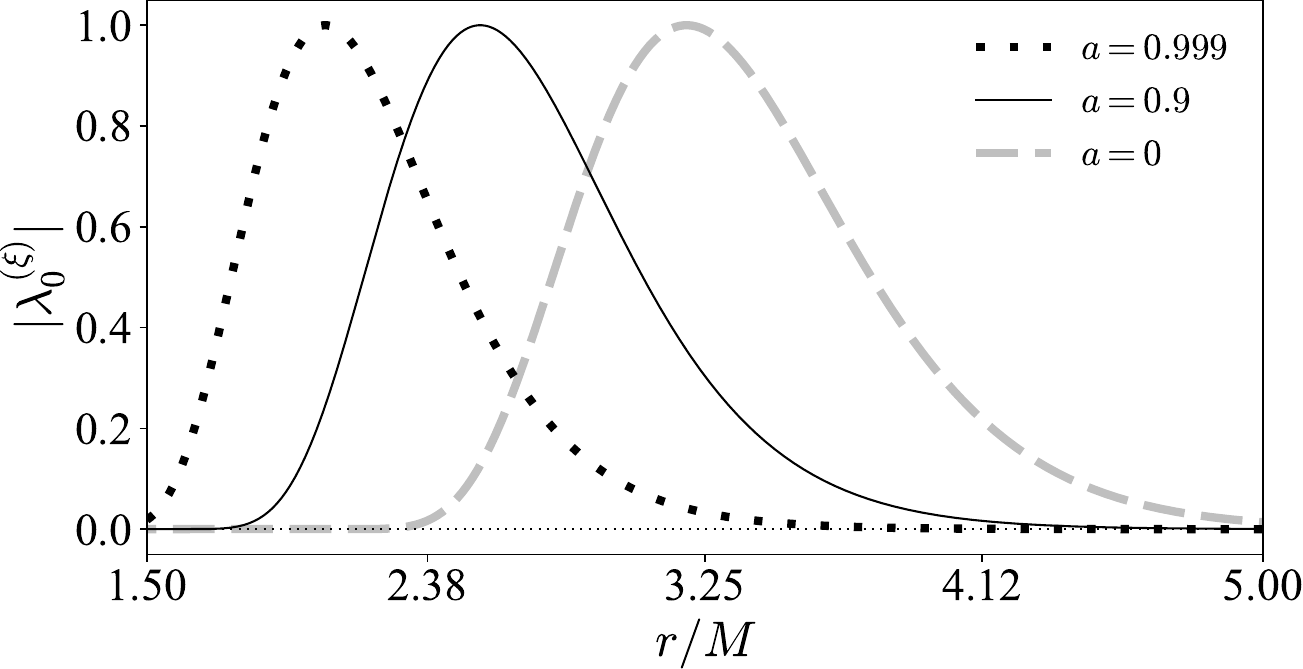}
                  \\ 
                  \vspace{-0.1cm}
                  \hspace{0.0081\textwidth}\includegraphics[width=0.4438\textwidth]{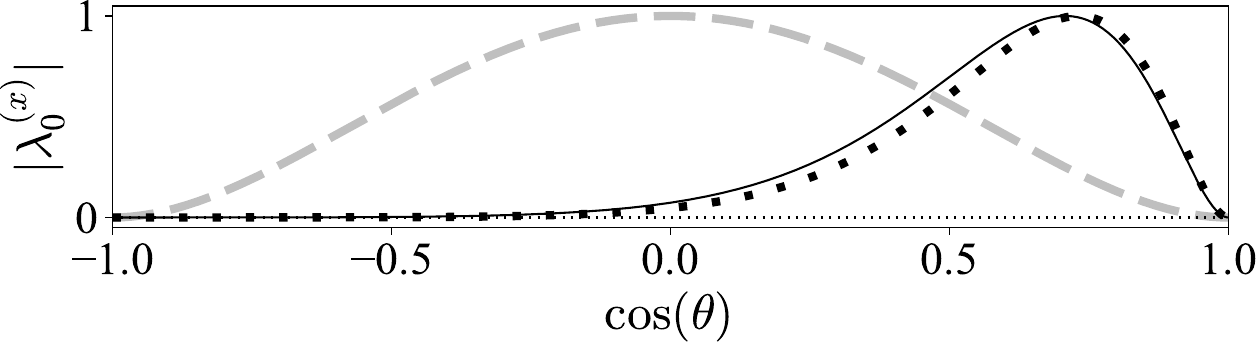}
            \end{tabular}
            &
            \begin{tabular}{c}
                  \hspace{0.2cm}\includegraphics[width=0.47\textwidth]{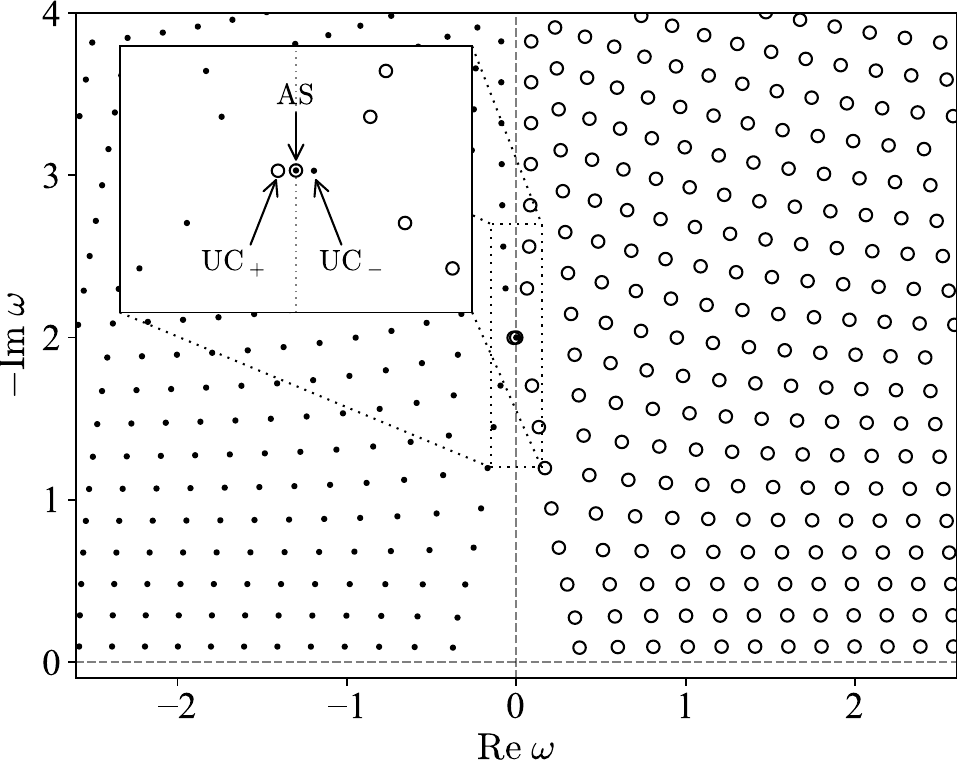}
                  \vspace{-0.1cm}
            \end{tabular}
      \end{tabular}
      \caption{
      Left: Absolute value of radial (top) and angular (bottom) weight functions derived from \tk{}'s equation for $(s,m)=(-2,0)$,  \bh{} spins $a\in\{0,0.9,0.999\}$, and  $K=-1$ (see \ceqn{e12}). 
      Right: Prograde (circles) and retrograde (dots) Schwarzschild \qnm{} frequencies with $(s,m)=(-2,2)$, computed with $e_{01}\approx-5.29-2.5\,i$ ($-5.29+2.5\,i$) for circles (dots), and $N_k=16$, $N_n=28$ (\EMlink{End Matter}). Algebraically special (AS) and unconventional (UC) \qnm{s} are indicated in the inset~\cite{Leung:2003eq,MaassenvandenBrink:2003as,Cook:2014cta,Andersson:1994tt,Berti:2025hly,Kubota:2026hdv}.
      {An oblique basis (see \ceqn{e12}) reveals the UC \qnm{s} without the need for an unphysical radial coordinate.}
      }
      \label{fig1}
\end{figure*}
\ipar{Reformulation of the Teukolsky equation}
The \qnm{s} of Kerr are the discrete spectrum of the linearly perturbed gravitational field equations~\cite{Kokkotas:1999bd,Nollert:1999ji,Berti:2009kk,Berti:2025hly,Press:1973zz,Teukolsky:1973ha,leaver85}.
We begin with the $t$-$\phi$-independent \tk{} equation, which governs the radial and polar dependence of spacetime curvature perturbations in vacuum~\cite{Teukolsky:1973ha,Leaver:1986JMP,Berti:2025hly},
\begin{align}
      \label{e1}
      \mathcal{O}_\alpha \, y_\alpha = 0 \; .
\end{align}
In \eqn{e1} and henceforth, Greek indices, \textit{e.g.} $\alpha$, are integers that uniquely map to the \qnm{s'} polar, radial and parity quantum numbers, $\alpha \leftrightarrow (\ell,n,p)$, where $p\in \{+,-\}$ refers to pro- and retrograde mode families, respectively~\cite{Berti:2025hly}.
The $\alpha^\text{th}$ \qnm{'s} spatial function is $y_\alpha(r,\theta)$, from which the mode's contribution to the overall curvature perturbation can be determined~\cite{Teukolsky:1973ha}, and $\mathcal{O}_\alpha$ is \tk{'s} $t$-$\phi$-independent partial differential operator~\cite{Wald:1978vm}.
{Being $t$-$\phi$ independent, $\mathcal{O}_\alpha$ implicitly depends on the \qnm{}'s complex-valued frequency, $\omega_\alpha$, and its azimuthal quantum number, $m$~\cite{London:2014cma,Berti:2014fga}.}
\par {In \tk{}'s original formulation, $y_\alpha$ is known to diverge at the \bh{} event horizon or at spatial infinity~\cite{Teukolsky:1973ha,Leaver:1986JMP,London:2023aeo}.}
However, the regular part of $y_\alpha$ may be accessed either by a Frobenius rescaling of $\mathcal{O}_\alpha$ that accounts for the \qnm{} boundary conditions (ingoing at the \bh{} horizon, outgoing at spatial infinity), or, equivalently, by the use of a variant of Cauchy-fixing hyperboloidal coordinates that accounts for the full singular structure of $\mathcal{O}_\alpha$~\cite{leaver85,London:2023aeo,Cook:2014cta,PanossoMacedo:2019npm,Vano-Vinuales:2015lhj,Jaramillo:2020tuu,Assaad:2025nbv,Besson2025,London:2026bpv,London:2026nmz}.
In both cases,
\begin{align}
      \label{e2}
      \mathcal{O}_\alpha = \mathcal{L}_0 + (-i\omega_\alpha)\,\mathcal{L}_1 - (-i\omega_\alpha)^2\,\sigma \; .
\end{align}
\par In \eqn{e2}, $\mathcal{L}_0$ is a second-order partial differential operator in $r$ and $\cos\theta$, and $\mathcal{L}_1$ is a first-order operator in the same variables~\cite{Ripley:2022ypi,Assaad:2025nbv}.
Further, $\sigma$ depends only on $r$, and factors of $-i\omega_\alpha$ indicate time differentiation.
{In \sm{}}, we give $\mathcal{L}_0$, $\mathcal{L}_1$, $\sigma$ and the required Frobenius rescaling, in terms of the black hole mass, $M$, spin, $a=|J|/M$, $s$ and $m$.
\par A judicious coordinate choice reframes \eqn{e2} so that the region of physical relevance, namely the \bh{} exterior, is emphasized~\cite{leaver85,London:2023aeo,London:2023idh}.
We use
\begin{align}
      \label{e3}
      \xi = \frac{r-r_+}{r-r_-} \;\; \text{ and } \;\; x = \frac{1}{2}(\cos\theta + 1) \; .
\end{align}
In \eqn{e3}, $r_+$ and $r_-$ are the locations of the outer and inner Kerr horizons, respectively~\cite{Bardeen:1972ApJ}.
All coefficients of derivatives in \eqn{e2} are polynomials in $x$ and $\xi$, and $\sigma$ is simply a linear function of $\xi$~\cite{ronveaux1995heun,NIST:DLMF,Fiziev:2010,Minucci:2024qrn,Leaver:1986JMP}.
\ipar{Symmetrization \& biorthogonality}
Using \eqns{e1}{e3}, we now unify three perspectives in \qnm{} research: (\textit{i}) the \SL{} symmetrization of Refs.~\cite{London:2023aeo,London:2023idh}, (\textit{ii}) the \qnm{} orthogonality of Refs.~\cite{Green:2022htq,Ma:2024qcv}, and (\textit{iii}) the first-order reduction of Refs.~\cite{Assaad:2025nbv,Besson2025}.

\par Reference~\cite{London:2023aeo} defined a \SL{} weight function under which the radial sector of $\mathcal{O}_\beta$ is symmetric.
When combined with the same result for \tk{'s} angular operator (see Refs.~\cite{London:2023aeo,London:2020uva}), the result is a \textit{scalar product} under which $\mathcal{O}_\beta$ is spatially symmetric: if $f$ and $g$ are smooth functions of $\xi$ and $x$, then
\begin{subequations}
      \label{e4}
      \begin{align}
            \label{e4a}
            \langle f | \mathcal{O}_\beta | g \rangle_\beta &= \int_0^1 \!\! \int_0^1 \lambda_\beta \, f \, (\mathcal{O}_\beta \, g) \, d\xi \, dx \,,\; \text{ and }
            \\ \label{e4b}
            \langle f | \mathcal{O}_\beta \, g \rangle_\beta &= \langle \mathcal{O}_\beta \, f | g \rangle_\beta \; . 
      \end{align}
\end{subequations}
The \SL{} weight function, $\lambda_\beta$, depends on the \qnm{} frequency, $\omega_\beta$, and is {given in \EMlink{End Matter} (EM)}.
Since $\lambda_\beta$ is known to diverge at either the horizon or spatial infinity, \eqn{e4a} must be regularized for use on the real line, as we discuss below~\cite{London:2023aeo,Berti:2025hly,Minucci:2026dgo}.
\par The scalar product (\ceqn{e4}) may be applied to the standard biorthogonality argument for quadratic eigenvalue problems~\cite{Ma:2024qcv,Atkinson:2011mpe} to yield a hyperboloidal version of the \qnm{} orthogonality reported in Refs.~\cite{Green:2022htq,Minucci:2026dgo}:
Let $y_\beta$ and $y_\alpha$ be two \qnm{s} (\textit{i.e.} \ceqn{e1} holds).
It follows that
\begin{subequations}
      \label{e5}
      \begin{align}
            \hspace{-0.15cm}
                        \label{e5a}
            \langle y_\beta | \mathcal{O}_\beta &- \mathcal{O}_\alpha | y_\alpha \rangle_\beta
            = \langle \mathcal{O}_\beta \, y_\beta | y_\alpha \rangle_\beta - \langle y_\beta | \mathcal{O}_\alpha \, y_\alpha \rangle_\beta  \; , 
            \\ \label{e5b}
            &= -i(\omega_\beta - \omega_\alpha) \, \langle y_\beta | \mathcal{L}_1 + i\sigma(\omega_\beta+\omega_\alpha) | y_\alpha \rangle_\beta \; .
      \end{align}
\end{subequations}
\Eqn{e5b} results from direct subtraction~(\ceqn{e2}).
The \rhs{} of \eqn{e5a} must be zero due to \eqn{e1}. Thus, \eqn{e5b} must also be zero, and so the standard orthogonality argument requires that
\begin{align}
      \label{e6}
      \int_0^1 \!\! \int_0^1 \lambda_\beta \, y_\beta \, [\mathcal{L}_1 + i\sigma(\omega_\beta+\omega_\alpha)] \, y_\alpha \, d\xi \, dx \; \propto \; \delta_{\alpha\beta} \; .
\end{align}
\Eqn{e6} is a statement of \qnm{} orthogonality in the hyperboloidal setting.
\par The appearance of \qnm{} frequencies in \eqn{e6} indicates a connection with the $2\times2$ matrix formulation of the \qnm{} eigenvalue problem~\cite{Assaad:2025nbv,Besson2025}.
This leverages the equivalence between \eqn{e1} and \eqn{e7}:
\begin{subequations}
      \label{e7}
\begin{align}
      \label{e7a}
      &\L \, \vec{y}_\alpha = -i\omega_\alpha \, \sigma \, \vec{y}_\alpha \; ,
      \;\; \text{with} \;\;
      \L = \begin{bmatrix} 0 & \sigma \\ \mathcal{L}_0 & \mathcal{L}_1 \end{bmatrix} ,
      \\ \label{e7b}
      &\vec{y}_\alpha = \begin{bmatrix} y_\alpha \\ \dot{y}_\alpha \end{bmatrix} ,
      \;\; \text{and} \;\;
      \dot{y}_\alpha = -i\omega_\alpha \, y_\alpha \; . 
\end{align}
\end{subequations}
From this perspective, we show in the \sm{} that \eqn{e6} is equivalent to the following bi-orthogonality statement:
\begin{align}
      \label{e8}
      \langle \vec{y}_\beta 
      \,|\, \sigma \hat{M} \,|\, \vec{y}_\alpha \rangle_\beta
      = \langle \adj{\hat{M}}_\beta  \sigma \vec{y}_\beta 
      \,|\, \vec{y}_\alpha \rangle_\beta \; \propto \; \delta_{\alpha\beta} \;,
\end{align}
{where} $\hat{M} = \begin{bmatrix} -\sigma^{-1}\mathcal{L}_1 & 1 \\ 1 & 0 \end{bmatrix}$, and its adjoint, $\adj{\hat{M}}_\beta$, is defined using \eqn{e4}, and so depends on $\omega_\beta$.
A dual \qnm{} vector may then be defined by grouping all $\beta$-dependent factors,
\begin{align}
      \label{e9}
      \vec{y}^{\,\beta} \doteq \lambda_\beta \,  \adj{\hat{M}}_\beta \, [\sigma   \,  \vec{y}_\beta] \; .
\end{align}
Since $\vec{y}^{\,\beta}$ diverges with $\lambda_\beta$, it follows that \eqn{e8} cannot be applied to numerical data, which exist only at real $\xi$ and $x$, without regularization.
One option is to multiply the integrand of \eqn{e8} by a Gaussian convergence factor, with complex parameters, and to extrapolate the result to the limit in which the factor is unity~\cite{Zeldovich:1961,Hardy:1949}.
In \sm{}, we show that this \textit{double-sided Gaussian regularization} recovers \qnm{} orthogonality from integrals at real radii only, for Schwarzschild and Kerr overtones, though at a working precision of hundreds of digits, which grows rapidly with the damping of the mode relative to its oscillation frequency.
We now develop an alternative, \textit{finite-basis regularization}, which links biorthogonality to \qnm{} completeness, and whose \qnm{} projections are computed in double precision.
\ipar{Spatially regular weights}
\Eqns{e7}{e8} are defined in a canonical $2$D basis.
We now consider a $2$D basis, $\mathbb{E}$, that is both complex-valued and oblique.
Let the elements of $\mathbb{E}$ be column vectors, $\vec{e}_p = (e_{p0}, e_{p1})$, where $p \in \{0,1\}$.
Further, let the dual basis vectors be $\vec{e}^{\,p} = (e^p_0, e^p_1)$.
Note that $\vec{e}^{\,p} = E^{pq}\,\vec{e}_q$, where Einstein summation has been used, $E^{pq}$ are the elements of $\hat{E}^{-1}$, and $\hat{E}$ has elements $\vec{e}_j\cdot\vec{e}_k$.
Thus, $\vec{e}^{\,a}\cdot\vec{e}_b = \delta^a_b$, and the change-of-basis matrix is $\vec{e}_p \, \vec{e}^{\,p\,\mathsf{T}}$~\cite{Axler:2015,Horm:1999ma,Christensen2003,heil2018metrics}.
\par When represented in $\mathbb{E}$, \eqn{e7} becomes
\begin{subequations}
      \label{e10}
      \begin{align}
            \label{e10a}
            &\mathscr{L}^a_{\;b} \, \psi^b_\alpha = -i\omega_\alpha \, \sigma \, \psi^a_\alpha \; , \;\; \text{with} \;\; \psi^k_\alpha = \vec{e}^{\,k\,\mathsf{T}} \vec{y}_\alpha \; , \;\; \text{and}
            \\ \label{e10b}
            &\mathscr{L}^a_{\;b} = \vec{e}^{\,a\,\mathsf{T}} \L \, \vec{e}_b = e^a_0 \, e_{b1} \, \sigma + e^a_1 \, (e_{b0}\,\mathcal{L}_0 + e_{b1}\,\mathcal{L}_1) \; .
      \end{align}
\end{subequations}
In \eqn{e10}, we have used Einstein notation, and following from \eqn{e10b}, the \SL{} weight of $\mathscr{L}^a_{\;b}$ is
\begin{subequations}
      \label{e11}
      \begin{align}
            \label{e11a}
            &\lambda^{(\mathbb{E})}_b  = \lambda^{(\xi)}_b \, \lambda^{(x)}_b \; , \;\; \text{with}
            \\ \label{e11b}
            &\lambda^{(x)}_b = x^{|m-s|} \, (1-x)^{|m+s|} \, e^{4 i a x \, e_{b1}/e_{b0}} \; ,
            \\ \label{e11c}
            &\lambda^{(\xi)}_b \hspace{0.04cm} = \xi^{-s+i a m/\delta+2(1+1/\delta)\frac{e_{b1}}{e_{b0}}}
            \\ \label{e11d}
            &\;\;\;\;\;\;\;\;\quad \times (1-\xi)^{2s+4\frac{e_{b1}}{e_{b0}}} \, e^{-4 \delta \frac{e_{b1}}{e_{b0}}/(1-\xi)} \; \; .
      \end{align}
\end{subequations}
In \eqn{e11}, $\lambda^{(\xi)}_b$ and $\lambda^{(x)}_b$ are, respectively, radial and angular weight functions, and $\delta=\sqrt{1-a^2}$.
While $\lambda^{(x)}_b$ is always finite, $\lambda^{(\xi)}_b$ may be zero or divergent at either the \bh{} event horizon or spatial infinity, depending on the sign of $s$~\cite{Leaver:1986JMP,London:2023aeo}.
Concurrently, the basis choice introduces a one-parameter freedom, \textit{i.e.} ${e_{b1}}/{e_{b0}}$, that is additively combined with $s$.
Thus, ${e_{b1}}/{e_{b0}}$ may be chosen such that one or both $\lambda^{(\mathbb{E})}_b$ are square integrable, and vanish at the domain boundaries (\EMlink{EM}).
We choose
\begin{align}
      \label{e12}
      e_{00} = 1 \, , \; e_{01} = |s| + i\pi K \, , \; e_{10} = 0 \, ,\; \text{and} \; e_{11} = 1 \; .
\end{align}
\par {
In \eqn{e12}, the $|s|$ ensures that \eqn{e11c} vanishes at $\xi=0$, and that \eqn{e11d} decays as $\xi \rightarrow 1$; thus, $\lambda^{(\mathbb{E})}_0$ is zero at the domain boundaries.
Further, $K$ is a real-valued \textit{phase factor} which, like complexification of $r$~\cite{Leung:PhysRevA.49.3057,Chen:2025sbz}, modulates the complex phase of $\lambda^{(\xi)}_0$.
Example weight functions for $K=-1$ are shown in the left panel of \fig{fig1}.}
Henceforth, the scalar product of interest is:
\begin{align}
      \label{e13}
      \braket{\vec{f}}{\vec{g}} = \int_0^1 \!\! \int_0^1 \vec{f}^{\,\mathsf{T}} \vec{g} \; \lambda^{(\mathbb{E})}_0 \, d\xi \, dx \; .
\end{align}
\begin{figure*}[htbp]
      \centering
      \begin{tabular}{cc}
            \includegraphics[width=0.48\textwidth]{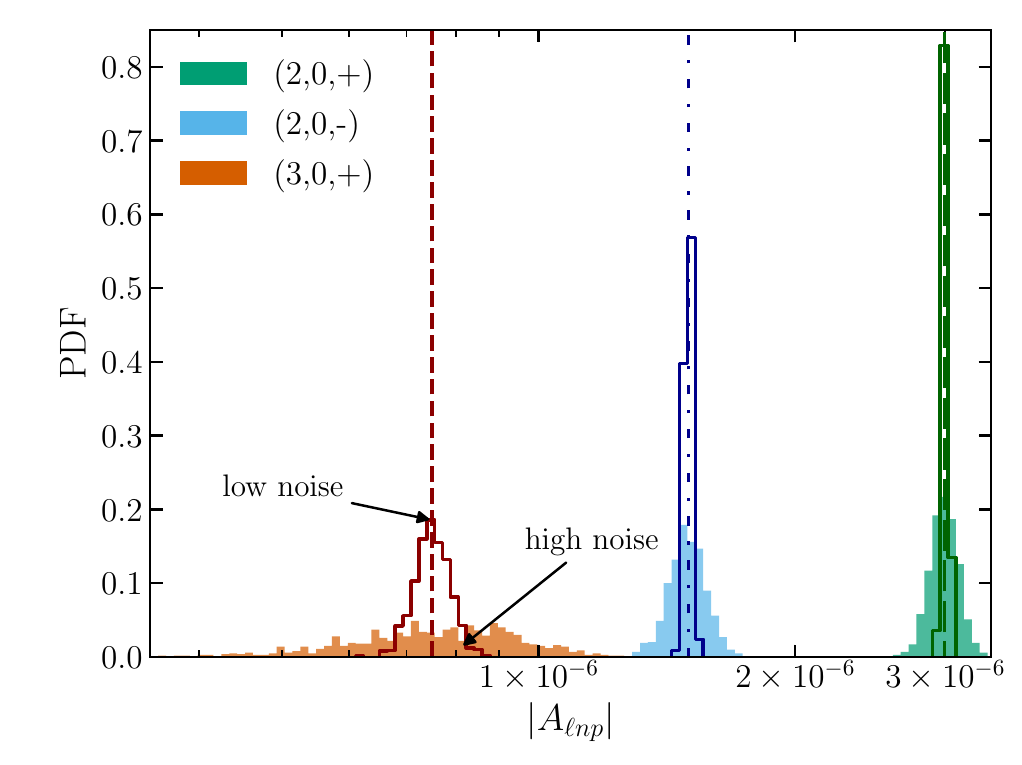}
            &
            \includegraphics[width=0.48\textwidth]{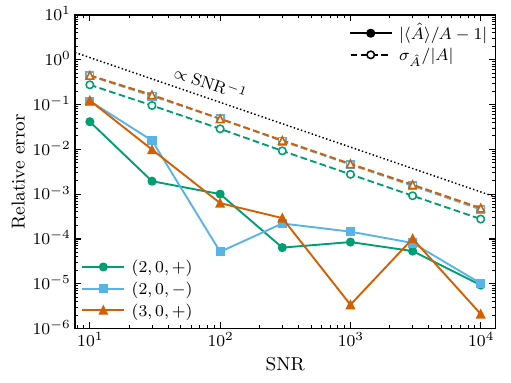}
      \end{tabular}
      \caption{ 
            \qnm{} amplitudes, $A_{\ell n p}$, recovered by projection (\ceqn{e19}) from $10^3$ realizations of mock data: Kerr \qnm{s} computed via Leaver's method ($a=0.7$, $s=-2$, $m=2$) and their time derivatives, plus white Gaussian noise of standard deviation $\sigma_{(N)}$.
            Modes are labeled $(\ell,n,p)$, with $p \in \{+, -\}$ denoting prograde and retrograde, respectively; injected amplitudes are $(3.0,1.5,0.75)\times10^{-6}$ for $(2,0,+)$, $(2,0,-)$ and $(3,0,+)$.
            {Left:} distributions of $|A_{\ell n p}|$ for $N=16$, with $\sigma_{(N)}=7\times10^{-6}$ ($1.4\times10^{-6}$) for filled (unfilled) histograms; vertical lines mark injected amplitudes.
            An injected $(4,0,+)$ mode is below the noise floor and is not shown.
            {Right:} relative error of the mean recovered amplitude (solid) and relative spread of recovered amplitudes (dashed) versus the corresponding $(2,0,+)$ mode signal-to-noise ratio, $\mathrm{SNR}=|A_{\ell n p}|/\sigma_{(N)}$ (\EMlink{EM}), for truncation $N=72$.
            The $(2,0,-)$ mode SNR is half of this and $(3,0,+)$ one quarter. Overtone recovery is shown in \sm{}.
            }
      \label{fig2}
\end{figure*}
\ipar{Discretization with specialized polynomials}
In Ref.~\cite{London:2023aeo} it was shown that, given the \SL{} weight, $\lambda^{(\mathbb{E})}_0$, one may apply the \gs{} process to generate polynomials that tridiagonalize the related confluent Heun operator, in this case $\mathscr{L}^a_{\;0}$~\cite{London:2023idh,Foucoin:2026dcr}.
Using \eqn{e13}, let the angular polynomials generated by $\lambda^{(x)}_0$ be $J_k(x)$, and let the radial polynomials generated by $\lambda^{(\xi)}_0$ be $P_n(\xi)$.
Together, $\vec{e}_p$, $J_k$ and $P_n$ induce a complete, orthonormal vector field that we henceforth refer to as $\mathbb{Q}$:
\begin{subequations}
      \label{e14}
      \begin{align}
            \label{e14a}
            \vec{\varphi}_\alpha &= J_k(x) \, P_n(\xi) \, \vec{e}_p \; , \;
            \\
            \label{e14b}
            \braket{\vec{\varphi}^\alpha}{\vec{\varphi}_\beta} &= \delta^\alpha_\beta \; ,
            \text{and} \;
            \IQ = \ketbra{\vec{\varphi}_\alpha}{\vec{\varphi}^\alpha} \; . 
      \end{align}
\end{subequations}
In \eqn{e14a}, $\vec{\varphi}_\alpha$ are elements of a basis on $\mathbb{Q}$.
In \eqn{e14b}, indices are raised and lowered using $E_{ab}$, and $\IQ$ is an identity operator on $\mathbb{Q}$.
\bpar{Numerical Precision} 
Extended precision is often needed in \bh{} \qnm{} calculations~\cite{Besson2025,London:2023idh,Cook:2014cta,CarneirodaCunhaCavalcante2021,Hatsuda2021}; Ref.~\cite{London:2023idh} traced this to the indefinite nature of \eqn{e13}, which may involve numbers smaller than machine precision, yet strictly \textit{non-zero}~\cite{Foucoin:2026dcr}.
As in Refs.~\cite{London:2023idh,London:2023aeo,Foucoin:2026dcr}, polynomial orders above $16$ need extended precision, so we use $64$ digits for the $J_k$, $P_n$ and their scalar products; double precision suffices for all matrix manipulations and \qnm{} projection.
\ipar{Spectral formulation}
When represented in $\mathbb{Q}$, the \qnm{} eigenvalue problem (\ceqn{e7}) is spectral:
\begin{subequations}
      \label{e15}
      \begin{align} 
            \label{e15a}
            \mathscr{L}^\mu_{\;\nu} \, \psi^\nu_\beta &= -i\omega_\beta \, S^\mu_{\;\alpha} \, \psi^\alpha_\beta \; , \, \text{with} \;\; \mathscr{L}^\mu_{\;\nu} = \langle \vec{\varphi}^\mu | \L | \vec{\varphi}_\nu \rangle ,
            \\  \label{e15b}
            \psi^\alpha_\beta &= \braket{\vec{\varphi}^\alpha}{\vec{y}_\beta} \; , \, \text{and} \;\; S^\mu_{\;\alpha} = \langle \vec{\varphi}^\mu | \sigma | \vec{\varphi}_\alpha \rangle \; .
      \end{align}
\end{subequations}
This differs from pseudospectral representations (\textit{e.g.} Refs.~\cite{Chung:2023wkd,Chung:2023zdq,Ripley:2022ypi,Assaad:2025nbv}) in that $\mathscr{L}^\mu_{\;\nu}$ is exactly tridiagonal in $k$ and $n$ when $p=0$.
When $p=1$, $\mathscr{L}^\mu_{\;\nu}$ is upper-triangular and lower-tridiagonal; $S^\mu_{\;\alpha}$ is exactly tridiagonal.
\par Numerical solution of \eqn{e15} is complicated by spectral pollution, branch cuts and the continuous spectrum~\cite{Davies2003math2145D,Lewin2008arXiv0812.2153L,BOULTON20161,Petropoulou:2014eug,London:2023idh}.
We mitigate these by comparing truncations of different sizes, and by using $K\neq0$ to move the branch cut~\cite{Leung:2003eq,Chen:2023ese}. 
{This cleanly reveals the \textit{unconventional} \qnm{s} which, for $a=0$, lurk just behind the negative imaginary axis~\cite{Leung:2003eq,MaassenvandenBrink:2003as,Kubota:2026hdv}.
This verifies our approach, and appears to be the first instance of these modes being resolved with a spectral method.}
\ipar{QNM projection}
Given a spectral representation of the \qnm{} problem, Ref.~\cite{London:2020uva} provides a potential link between biorthogonality and completeness. Let $\hat{T}$ be the matrix whose elements are $\psi^\alpha_\beta$, meaning that
\begin{align}
      \label{e16}
      \hspace{-0.101cm}
      \hat{T} = \IQ \ketbra{\vec{y}_\beta}{\vec{\varphi}^\beta}
      = \ket{\vec{\varphi}_\alpha} \braket{\vec{\varphi}^\alpha}{\vec{y}_\beta} \bra{\vec{\varphi}^\beta}
      = \ket{\vec{\varphi}_\alpha}  \psi^\alpha_\beta  \bra{\vec{\varphi}^\beta} \, .
\end{align}
If $\hat{T}^{-1}$ exists, then, equivalently~\cite{Christensen2003}, there exist dual modes, $\vec{z}^{\,\alpha}$, such that
\begin{subequations}
      \label{e17}
      \begin{align}
                  \label{e17a}
            \hat{T}^{-1} = \ketbra{\vec{\varphi}_\alpha}{\vec{z}^{\,\alpha}}
            &= \ket{\vec{\varphi}_\alpha} \, \tilde{\psi}^\alpha_\beta \, \bra{\vec{\varphi}^\beta} \; ,
            \\ \label{e17b}
            \text{where} \;\;\tilde{\psi}^\alpha_\beta &= \braket{\vec{z}^{\,\alpha}}{\vec{\varphi}_\beta} \; . 
      \end{align}
\end{subequations}
Since $\hat{T}^{-1}\hat{T} = \IQ$, it follows that
\begin{subequations}
      \label{e18}
      \begin{align} 
            \label{e18a}
            \ket{\vec{z}^{\,\alpha}} &= \ket{\vec{\varphi}^\mu} \braket{\vec{\varphi}_\mu}{\vec{z}^{\,\alpha}} = \tilde{\psi}^\alpha_\mu \; \ket{\vec{\varphi}^\mu} \; ,
            \\ \label{e18b}
            \braket{\vec{z}^{\,\alpha}}{\vec{y}_\beta} &= \delta^\alpha_\beta \, ,\,\; \text{and} \;\; \IQ = \ketbra{\vec{y}_\alpha}{\vec{z}^{\,\alpha}} \; .
      \end{align}
\end{subequations}
In \eqn{e18a}, $\tilde{\psi}^\alpha_\mu$ are the expansion coefficients of the dual \qnm{s} represented using $\vec{\varphi}^\mu$.
For any $N\times N$ truncation of the \qnm{} problem, $\hat{T}^{-1}$ will exist when the \qnm{} frequencies encompassed are unique (as is the case for Kerr and Schwarzschild), and $\mathbb{Q}$ has no elements such that $\braket{\vec{\varphi}^\alpha}{\vec{\varphi}_\alpha}=0$~\cite{brauer1964,sibuya1966,London:2020uva}.
As in Refs.~\cite{London:2023idh,Besson2025,Kubota:2026hdv}, we find no evidence that is the case.
\par Together, \eqnsa{e13}{e18} provide a scalar product with a regular weight, the \qnm{s'} orthogonal duals, and a projection operator, $\ketbra{\vec{y}_\alpha}{\vec{z}^{\,\alpha}}$, meaning that spacetime curvature data defined on a space-like hypersurface, $\ket{\vec{d}}$, may be exactly represented as a \qnm{} sum~\cite{London:2020uva,Courant1954,Christensen2003},
\begin{align}
      \label{e19}
      \ket{\vec{d}} = \IQ \ket{\vec{d}} = \ket{\vec{y}_\alpha} \braket{\vec{z}^{\,\alpha}}{\vec{d}} \; .
\end{align}
In practice, $\ket{\vec{d}}$ comprises the field and its time derivative on a single space-like slice, which are standard outputs of numerical evolutions; no time series or choice of fitting window is needed.
\par \Fig{fig2} shows the results of injection-recovery experiments, where $y_\alpha$ were computed using Leaver's method~\cite{leaver85}, and select \qnm{s} were embedded in Gaussian noise (details in caption and \EMlink{EM}).
There, it is demonstrated that \eqn{e19}, though truncated, enables the amplitude recovery of different types of \qnm{s}, including retrograde modes; overtones are likewise recovered (\sm{}).
\ipar{Projection in practice} 
Like spherical harmonic representations~\cite{Ruiz:2007yx}, \eqn{e19} is truncated using a finite number of \qnm{s}, $N$, and \textit{in principle} only provides an exact representation as $N\rightarrow\infty$~\cite{Ciattaglia:2026uie,Warnick:2022hnc}.
In this limit, consistency between \eqnsa{e8}{e18b} requires that
\begin{align}
      \label{e20}
      \lim_{N\rightarrow\infty} \vec{z}^{\,\beta}_{(N)} \; = \;   ({\lambda_\beta}/{\lambda^{(\mathbb{E})}_0}) \; \adj{\hat{M}}_\beta \, [\sigma   \,  \vec{y}_\beta]  \; .
\end{align}
\par \Eqn{e20} is highly instructive: 
(\emph{i}) Since $\lambda^{(\mathbb{E})}_0$ depends on the choice of basis (\emph{e.g.} \ceqn{e12}), so too does the spatial behavior of $\vec{z}^{\,\beta}_{(N)}$.
(\emph{ii}) Since $\vec{z}^{\,\beta}_{(N)}$ follows from truncation of $\hat{T}$, \textit{i.e.} $\hat{T}_{(N)}$, the condition number of $\hat{T}_{(N)}$, $C_{(N)}$, is also sensitive to the choice of basis.
Together, these points communicate an important lesson.
For spatially regular weights, ${\lambda_\beta}/{\lambda^{(\mathbb{E})}_0}$ is irregular, and so truncation yields a {finite} $C_{(N)}$ that increases as $N$ increases.
\par This is the sense in which truncation is a regularization: for any finite $N$, the duals $\vec{z}^{\,\beta}_{(N)}$ are regular, and \eqn{e19} involves only convergent integrals over the real line, while the divergence of \eqn{e9} is recovered only as $N\rightarrow\infty$.
Like the width of a Gaussian convergence factor, $N$ therefore sets a trade-off, where larger $N$ represents the data more completely, but the growth of $\vec{z}^{\,\beta}_{(N)}$, and so of $C_{(N)}$, amplifies noise and round-off error in $\braket{\vec{z}^{\,\alpha}}{\vec{d}}$.
Depending on the physical parameters, extended precision will therefore be needed to accurately compute $\vec{z}^{\,\beta}_{(N)}$ for sufficiently large $N$.
\par The right panel of \fig{fig2} shows the resulting behavior for $N=72$ ($6$ angular and $6$ radial polynomials for each $\vec{e}_p$).
The spread of recovered amplitudes decreases as $\mathrm{SNR}^{-1}$, with no sign of a floor, and for $\mathrm{SNR}\gtrsim100$ the mean recovered amplitude agrees with the injected value to within its statistical error.
At this truncation, \qnm{} projection is therefore limited by noise rather than by $C_{(N)}$.
At fixed SNR, the spread instead grows with $N$, by roughly three orders of magnitude from $N=8$ to $N=128$ (\EMlink{EM}), as expected from the growth of $\vec{z}^{\,\beta}_{(N)}$.
\par Content that is not a \qnm{} sum, such as the prompt response or late-time tails, is not input to $\hat{T}$.
Such content is not rejected, but is represented by, and so biases, the recovered amplitudes.
Applying projection on successive slices, as discussed below, separates the two, since only \qnm{} content evolves as $e^{-i\omega_\alpha t}$.
\ipar{Outlook}
\Eqn{e8} draws upon previous approaches~(\ceqns{e4}{e7}) to introduce a new perspective on \qnm{} orthogonality in the hyperboloidal setting.
This is a starting point for our central results, \eqns{e11}{e19}, which establish that, under finite-basis regularization, spatial \qnm{} orthogonality can be realized by integration over the real numbers~(\ceqn{e13}).
Unlike time-domain fitting and filtering~\cite{Baibhav:2023clw,Nee:2023osy,Ma:2023vvr,Giesler:2024hcr,Weller:2026wjh,Bourg:2026clj}, projection uses data on a single slice, requires no choice of start time or fitting window, and returns one amplitude per \qnm{}, with an uncertainty set by the noise and the truncation size.
Applied on successive slices, projection yields amplitudes as functions of time, whose agreement with $e^{-i\omega_\alpha t}$ directly tests whether, and when, the \qnm{s} dominate.
\par We emphasize that $\hat{T}$, and therefore the dual \qnm{s}, $\vec{z}^{\,\alpha}$, can be computed \textit{without} solving \eqn{e15}; only the computation of the \qnm{} spatial functions, and the spatial basis (\ceqn{e14}) are needed~\cite{London:2023idh,Foucoin:2026dcr}. 

\par The present work establishes a practical framework for future work to build upon.
{Since we use regular \qnm{} functions on a compact domain, our results are well suited to \nr{} simulations that use Cauchy-characteristic and hyperboloidal methods~\cite{Scheel:2025jct,Vano-Vinuales:2014koa,Hilditch:2016xku,Rinne:2009qx,Ma:2023qjn,Moxon:2021gbv,Zenginoglu:2026foh}.}
The essential next step is to adapt our framework, formulated in a fixed gauge, to the dynamical gauges of generic \nr{} simulations~\cite{London:2026bpv,London:2026nmz}.
This would enable routine, in-situ extraction of \qnm{} amplitudes, directly from the evolved spacetime.
Amplitudes so obtained from simulations would, in turn, sharpen the ringdown models used to analyze detector data, to which projection itself does not apply.
\par Further, the spectral formulation (\ceqn{e15}) is itself an efficient \qnm{} solver.
Without initial guesses, it can yield $198$ Kerr \qnm{s} with a median relative error of $2\times10^{-7}$ (\sm{}).
Spectral methods already provide \qnm{} frequencies beyond \gr{}. 
There, we expect our dual \qnm{s}, spectral method, and projection to be directly applicable, with the potential to yield new insights into the structure of \qnm{s} in modified gravity~\cite{Chung:2024ira,Chung:2025gyg,Husken:2026axq,London:2026bpv}.
\bpar{Acknowledgements} The authors thank Alejandro Cárdenas-Avendaño, Katy Clough, Marica Minucci, Harald Pfeiffer, Bernard Whiting, Aaron Zimmerman, Hengrui Zhu and Tjonnie Li for supportive discussions. 
Lionel London was supported by the UK Royal Society {URF{\textbackslash}R1{\textbackslash}211451}. 
Stef Husken was supported in part by the Belgian Federal Science Policy Office in the framework of
the PRODEX Program of the European Space Agency under contract number PEA4000144253, and by the
KULeuven under grant C16/25/010 ``Holography on the Horizon''. Stef Husken
acknowledges funding from the Research Foundation -- Flanders (FWO, Fonds Wetenschappelijk Onderzoek)
through a PhD Fellowship under FWO Grant No. 11AK127N.
Davina Nwachukwu was supported by UK Royal Society enhancement grant {RF{\textbackslash}ERE{\textbackslash}231043} and by the King's College London (KCL) Department of Physics.
Melize Ferrus was supported by UK Science and Technology Facilities Council grant ST/Y509280/1.
Michelle Foucoin was supported by UK  Royal Society enhancement grant {RF{\textbackslash}ERE{\textbackslash}210040} and by the KCL Department of Physics.
\bpar{Data availability}
The data sets, \textit{Mathematica} notebooks and \textit{Python} scripts used in this work are available from the corresponding authors upon reasonable request.
\bpar{Use of generative AI} All key physical and mathematical insights were accomplished by the authors. 
Generative-AI tools (Anthropic's Claude Opus 4.7--5.6) were used during this work to assist with manuscript preparation, code review, and the development and debugging of parts of the validation and test infrastructure. 
We followed the polycritical method~\cite{London:2026ai}, with AI use limited to activities I--IV of its taxonomy (\textit{i.e.} AI was not used for conjecture and refutation).
All AI-assisted code and text were independently inspected and validated by the authors.
The authors take full responsibility for the content of this work.
\bibliography{references.bib}
\input{foo-endmatter}
\clearpage
\input{foo-supplement}
\end{document}

%% file: macro.tex

\newenvironment{aside}
    {\begin{addmargin}[1em]{2em}
\begin{center} \noindent\rule{0.65\paperwidth}{0.4pt} \end{center}
    }
    {
    \begin{center} \noindent\rule{0.65\paperwidth}{0.4pt} \end{center}
\end{addmargin}
    }

\newcommand\xquote[1]{``#1"}
\newcommand\psinr[2]{$\psi_{{#1}{#2}}^{NR}$}
\newcommand\red[1]{{\color{red} #1}}
\newcommand\redst[1]{\red{\st{#1}}}
\newcommand\bred[1]{{\color[rgb]{0.75,0.0,0.0} \textbf{#1}}}
\newcommand\green[1]{{\color[rgb]{0.0,0.60,0.08} #1}}
\newcommand\blue[1]{{\color[rgb]{0,0.20,0.65} #1}}
\newcommand\cyan[1]{{\color[HTML]{00c3ff} #1}}
\newcommand\bluey[1]{{\color[rgb]{0.11,0.20,0.4} #1}}
\newcommand\gray[1]{{\color[rgb]{0.7,0.70,0.7} #1}}
\newcommand\grey[1]{{\color[rgb]{0.7,0.70,0.7} #1}}
\newcommand\white[1]{{\color[rgb]{1,1,1} #1}}
\newcommand\darkgray[1]{{\color[rgb]{0.3,0.30,0.3} #1}}
\newcommand\orange[1]{{\color[rgb]{.86,0.24,0.08} #1}}
\newcommand\purple[1]{{\color[rgb]{0.45,0.10,0.45} #1}}
\newcommand\note[1]{\colorbox[rgb]{0.85,0.94,1}{\textcolor{black}{\textsc{\textsf{#1}}}}}

\newcommand*{\figfactor}{0.495}

\def\m#1{{\hat{#1}}} 
\def\ma#1{{\hat{#1}_{\bm{a}}}} 
\newcommand{\mlam}{{\bm{\lambda}}}
\newcommand{\lam}{{\lambda}}
\newcommand{\mLam}{{\bm{\Lambda}}}
\newcommand{\bigo}[1]{{\cal O}({#1})}
\renewcommand{\braket}[2]{ {\langle {#1} \, | \, {#2} \rangle} }
\renewcommand{\bra}[1]{ \langle {#1} |  }
\renewcommand{\ket}[1]{ | {#1} \rangle }
\renewcommand{\ketbra}[2]{ \ket{#1}\bra{#2} }
\newcommand{\tx}[1]{\text{#1}}
\def\T{\dagger}

\definecolor{lightblue}{rgb}{.82,.88,0.95}
\definecolor{lightred}{rgb}{0.95,.86,0.86}
\definecolor{yellow}{rgb}{0.95,0.95,0.86}
\definecolor{green}{rgb}{.90,1,0.95}
\definecolor{lightpurple}{rgb}{.95,0.85,0.95}

\def\prd{Phys.Rev.D}
\def\gt{Georgia Tech}
\def\tk{{Teukolsky}}
\def\mpl{multipole}
\def\ee{Einstein's equations}
\def\toolkit#1{NRDA--Toolkit{#1}}
\def\wf#1{waveform#1}
\def\gr#1{general relativity#1
  (GR#1)\gdef\gr{GR}}
\def\gwa#1{Gravitational Wave Astrophysics#1}
\def\gwf#1{gravitational waveform#1}
\def\gwa#1{\gw{} astronomy#1}
\def\grad#1{gravitational radiation#1}
\def\nht#1{No-Hair Theorem#1}
\def\rm#1{\mathrm{#1}}

\def\prt#1{Part~(\ref{#1})}
\def\Apx#1{Appendix~(\ref{#1})}
\def\apx#1{Appx.~(\ref{#1})}
\def\capx#1{Appx.~\ref{#1}}
\def\ch#1{Chapter~(\ref{#1})}
\def\cch#1{Chapter~\ref{#1}}
\newcommand{\chs}[2]{Chapters~(\ref{#1}-\ref{#2})}
\newcommand{\cchs}[2]{Chapters~\ref{#1}-\ref{#2}}
\def\Sec#1{Section~\ref{#1}}
\def\SL{Sturm-Liouville}
\def\sec#1{Sec.~\ref{#1}}
\def\csec#1{Sec.~\ref{#1}}
\newcommand{\csecs}[2]{Secs.~\ref{#1}-\ref{#2}}
\def\tk#1{Teukolsky#1}
\newcommand{\secs}[2]{Secs.~\ref{#1}-\ref{#2}}
\newcommand{\secsa}[2]{Sec.~\ref{#1} and Sec.~\ref{#2}}
\def\Tbl#1{Table~(\ref{#1})}
\def\tbl#1{Table~(\ref{#1})}
\def\ctbl#1{Table~\ref{#1}}
\def\Fig#1{Figure~\ref{#1}}
\def\fig#1{Fig.~\ref{#1}}
\def\cfig#1{Fig.~\ref{#1}}
\newcommand{\figs}[2]{Figures~(\ref{#1}-\ref{#2})}
\newcommand{\Figs}[2]{Figures~(\ref{#1}-\ref{#2})}
\newcommand{\Figsa}[2]{Figures~(\ref{#1}) and (\ref{#2})}
\def\Eqn#1{Equation~(\ref{#1})}
\def\eqn#1{Eq.~(\ref{#1})}
\def\ceqn#1{Eq.~\ref{#1}}
\newcommand{\Eqns}[2]{Equations~(\ref{#1}-\ref{#2})}
\newcommand{\Eqnsa}[2]{Equations~(\ref{#1}) and (\ref{#2})}
\newcommand{\eqns}[2]{Eqs.~(\ref{#1}-\ref{#2})}
\newcommand{\eqnsa}[2]{Eqs.~(\ref{#1}) and (\ref{#2})}
\newcommand{\ceqns}[2]{Eqs.~\ref{#1}-\ref{#2}}
\newcommand{\ceqnsa}[2]{Eqs.~\ref{#1} and \ref{#2}}

\def\tridiag#1{tridiagonal#1}
\def\ply#1{{polynomial#1}}
\def\plys{{polynomials}}
\def\orthog{orthogonality}
\def\da#1{data analysis#1}
\def\sw{spin weighted}
\def\swsh{spin weighted spherical harmonic}
\def\lal#1{LIGO Analysis Library#1
  (LAL#1)\gdef\lal{LAL}}
\def\nrda#1{\nr{} Data Analysis#1
  (NRDA#1)\gdef\nrda{NRDA}}
\def\tt#1{\textit{transverse--traceless}#1
  (TT#1)\gdef\tt{TT}}
\def\et#1{Einstein Telescope#1
  (ET#1)\gdef\et{ET}}
\def\ce#1{Cosmic Explorer#1
  (CE#1)\gdef\ce{CE}}
\def\ego#1{European Gravitational Observatory#1
  (EGO#1)\gdef\ego{EGO}}
\def\lisa#1{Laser Interferometer Space Antenna#1
  (LISA#1)\gdef\lisa{LISA}}
\def\ligo#1{Laser Interferometer Gravitational Wave Observatory#1
  (LIGO#1)\gdef\ligo{LIGO}}
\def\igwn#1{International Gravitational Wave Network#1
  (IGWN)\gdef\igwn{IGWN}}
\def\lvk#1{LIGO-Virgo-Kagra collaboration#1
  (LVK)\gdef\lvk{LVK}}
\def\lv#1{#1
(LIGO-Virgo#1)\gdef\lv{LV}}
\def\virgo#1{Virgo#1}
\def\aligo#1{Advanced LIGO#1
  (Adv. LIGO#1)\gdef\aligo{Adv. LIGO}}
\def\snr#1{signal to noise ratio#1
  (SNR#1)\gdef\snr{SNR}}
\def\psd#1{power spectral density#1
  (PSD#1)\gdef\psd{PSD}}
\def\rom#1{reduced order model#1
  (ROM#1)\gdef\rom{ROM}}
\def\gatech#1{Georgia Institute of Technology#1
  (GaTech#1)\gdef\gatech{GaTech}}
\def\ffi#1{Fixed-Frequency Integration#1
  (FFI#1)\gdef\ffi{FFI}}
\def\sxs#1{Simulating Extreme Spacetimes#1
  (SXS#1)\gdef\sxs{SXS}}
\def\bam#1{Bifunctional Adaptive Mesh#1
  (BAM#1)\gdef\bam{BAM}}
\def\adm#1{Arnowitt-Deser-Misner
	(ADM#1)\gdef\adm{ADM}}
\def\frmse#1{Fractional Root-Mean Square Error
	(FRMSE)\gdef\frmse{FRMSE}}
\def\natpolys#1{\bh{} natural polynomials#1}
\def\Bhp#1{Black hole polynomials#1}
\def\bhp#1{black hole polynomials#1
	(BH polynomial#1)\gdef\bhp{BH polynomial#1}}
\def\pj#1{Pollaczek–Jacobi#1}
\def\pjp#1{\pj{} polynomial#1}
\def\bio#1{biorthogonal#1}
\def\bh#1{black hole#1
 (BH#1)\gdef\bh{BH}}
\def\bbh#1{binary black hole#1
 (BBH#1)\gdef\bbh{BBH}}
\def\bhb#1{\bh{} binary#1}
\def\slt#1{Sturm-Liouville theory#1}

\def\qnm#1{quasinormal mode#1
(QNM#1)\gdef\qnm{QNM}}
\def\Qnm#1{Quasi-Normal Mode#1}
\def\Qnms{Quasi-Normal Modes}
\def\eob#1{Effective One Body#1
  (EOB#1)\gdef\eob{EOB}}
\def\sm#1{Supplemental Material#1
 (SM#1)\gdef\sm{SM}}
\def\sws#1{spheroidal harmonics of spin weight -2#1}
\def\swy#1{spherical harmonics of spin weight -2#1}
\def\gw#1{gravitational wave#1}
\def\gwa#1{gravitational wave astronomy#1}
\def\pn#1{Post-Newtonian#1
 (PN#1)\gdef\pn{PN}}
\def\pnl#1{post-Newtonian-like#1
  (PN-like#1)\gdef\pnl{PN-like}}
\def\NR{{\text{NR}}}
\def\nr{numerical relativity
 (NR)\gdef\nr{NR}}
\def\pt{\bh{} perturbation theory}
\def\GOLS#1{\textit{greedy ordinary least-squares}#1}
\def\rd{ringdown}
\def\imr{inspiral-merger-ringdown}
\def\cbc#1{compact object coalescence#1}
\def\bbc#1{\bbh{} coalescence#1}
\def\pc#1{principle component#1}
\def\pca#1{principle component analysis#1
  (PCA#1)\gdef\pca{PCA}}
\def\svd#1{Singular Value Decomposition#1
  (SVD#1)\gdef\svd{SVD}}
\def\gs#1{Gram-Schmidt#1}
\def\bhp#1{black hole polynomial#1}
\newcommand{\y}[2]{ {_{#1}}Y_{#2} }
\def\sylm{ \y{s}{\ell m } }
\def\mo{\mathcal{D}}
\def\adjmo{{\mathcal{D}}^{\dagger}}
\def\yo{\mathcal{D}_Y}
\def\adjyo{{\mathcal{D}_Y}^{\hspace{-2pt}\dagger}}
\def\ro{\mathcal{D}_R}
\def\adjro{{\mathcal{D}_R}^{\hspace{-2pt}\dagger}}
\def\bo{\mathcal{D}_B}
\def\adjbo{{\mathcal{D}_B}^{\hspace{-2pt}\dagger}}
\def\so{\mathcal{D}_S}
\def\adjso{{\mathcal{D}_S}^{\hspace{-2pt}\dagger}}
\def\to{\mathcal{D}_T}
\def\adjto{{\mathcal{D}_T}^{\hspace{-2pt}\dagger}}
\def\adj#1{{#1}^{\dagger}}
\def\dadj#1{{#1}^{\ddag}}
\def\ethp{\eth}
\def\ethm{{\eth'}}
\def\A{{\L m}}
\def\a{{\alpha}}
\def\mcl{\mathcal{L}}
\def\mct{{\mathcal{T}}}
\def\mcv{{\mathcal{V}}}
\def\cmcv{{\mcv^*}}
\def\cmct{{\mct^*}}
\def\tmct{{\tilde{\mct}}}
\def\tmcv{{\tilde{\mcv}}}
\def\mclo{{\mathcal{L}_o}}
\def\mcto{{\mathcal{T}_o}}
\def\mcvo{{\mathcal{V}_o}}
\def\cmcvo{{{\mcv_o^*}}}
\def\cmcto{{{\mct_o^*}}}
\def\tmcto{{\tilde{\mct}_o}}
\def\tmcvo{{\tilde{\mcv}_o}}
\def\tmcl{\tilde{\mcl}}
\def\mcp{\mathcal{P}}
\def\mcq{\mathcal{Q}}
\def\amcl{\adj{\mcl}}
\def\cmcl{{\mcl^*}}
\def\sjk{{\sigma_{\lp\ell}}}
\def\mcD{\mathcal{D}}
\def\mcL{\mathcal{L}}
\def\mcT{\mathcal{T}}
\def\mcV{\mathcal{V}}
\def\mcP{\mathcal{P}}
\def\mcQ{\mathcal{Q}}
\def\Lo{ {\mathcal{K}} }
\def\I{\hat{\mathbb{I}}}
\def\IQ{\hat{\mathbb{I}}_\mathbb{Q}}
\def\max{\mathrm{max}}

\def\gs{Gram-Schmidt}
\def\polys{polynomials}

\def\lMn{{{\ell \M n}}}
\def\lmn{{{\ell m n}}}
\def\lmin{{{\ell_\mathrm{min}}}}
\def\lpmn{{{\ell' m n}}}
\def\lpmnp{{{\ell' m n'}}}
\def\lm{{{\ell m}}}
\def\lpm{{{\ell' m}}}
\def\l{{{\ell}}}
\def\n{{\bar{n}}}
\def\lmbn{{{\ell m \n}}}
\def\lpmbn{{{\ell' m \n}}}
\def\lp{{{\ell'}}}
\def\np{{{n'}}}
\def\pp{p}

\mathchardef\minus = "002D
\newcommand{\swY}[4][]{{}_{{}_{#2}}\!Y^{#1}_{#3}(#4)}
\newcommand{\swSH}[5][]{{}_{{}_{#2}}S^{#1}_{#3}(#4;#5)}
\newcommand{\swS}[5][]{{}_{{}_{#2}}S^{#1}_{#3}(#4;#5)}
\newcommand{\scA}[4][]{{}_{{}_{#2}}A^{#1}_{#3}(#4)}
\newcommand{\YSH}[3][]{\mathcal{A}^{#1}_{#2}(#3)}

\def\LMaster{ \mathcal{L}_{t r \theta \phi} }
\def\LMasterB{ \mathcal{L}_{t r u \phi} }
\def\rp{ r_{+} }
\def\rm{ r_{-} }

\def\rhs{right-hand side}
\def\lhs{left-hand side}
\def\te{\tk{'s} equation}

\def\L{\hat{\mathcal{L}}}

\newcommand{\brak}[2]{ \braket{#1}{#2} }
%
\newcommand*{\factor}{0.95} 
\newcommand*{\rscale}{1.3}

\newcommand{\hlgreen}[1]{\sethlcolor{green}\hl{#1}{\sethlcolor{yellow}}}
\newcommand{\hlyellow}[1]{\sethlcolor{yellow}\hl{#1}{\sethlcolor{yellow}}}
\newcommand{\hlblue}[1]{\sethlcolor{lightblue}\hl{#1}{\sethlcolor{yellow}}}
\newcommand{\hlred}[1]{\sethlcolor{lightred}\hl{#1}{\sethlcolor{yellow}}}
\newcommand{\hlpurple}[1]{\sethlcolor{lightpurple}\hl{#1}{\sethlcolor{yellow}}}

\newcommand{\qnms}{\qnm{s}}

\def\check#1{\red{#1}}
\def\new#1{\blue{#1}}
\def\remove#1{\hlred{#1}}
\newcommand{\cw}{\tilde{\omega}}
\newcommand{\CW}{\tilde{\Omega}}
\newcommand{\CWr}{{\Omega}^{\mathrm{r}}}
\newcommand{\CWc}{{\Omega}^{\mathrm{c}}}
\newcommand{\SC}{\mathcal{K}}
\newcommand{\CC}{\mathcal{C}}
\newcommand{\SCr}{\mathcal{K}^{\mathrm{r}}}
\newcommand{\SCc}{\mathcal{K}^{\mathrm{c}}}
\newcommand{\lalapprox}{\texttt{MMRDNS}}
\def\jf{j_f}
\def\mf{M_f}
\newcommand{\LL}{\bar{l}}
\newcommand{\MM}{\bar{m}}
\def\gmvp#1{greedy-multivariate-polynomial#1
  (\texttt{GMVP}#1)\gdef\gmvp{\texttt{GMVP}}}
\def\gmvr#1{greedy-multivariate-rational#1
  (\texttt{GMVR}#1)\gdef\gmvr{\texttt{GMVR}}}

\def\PaperOne{\hyperlink{cite.London:2023aeo}{Paper {I}}}
\def\PaperTwo{\hyperlink{cite.London:2023idh}{Paper {II}}}
\def\ccHp#1{canonical confluent Heun polynomial#1}
\def\CcHp#1{Canonical confluent Heun polynomial#1}
\def\cHp#1{confluent Heun polynomial#1}
\def\CHp#1{Confluent Heun polynomial#1}
\def\cp#1{canonical polynomial#1}
\def\i{(\textit{i})}
\def\ii{(\textit{ii})}
\def\iii{(\textit{iii})}
\def\ci{\textit{i}}
\def\cii{\textit{ii}}
\def\ciii{\textit{iii}}
\def\monm#1{\langle\xi^{#1}\rangle}
\def\wrt{with respect to }
\def\pspm{{p_\star^\pm} }
\def\psp{{p_\star^+} }
\def\psm{{p_\star^-} }
\def\LcH{ \hat{L}{_{p}}^{(\tx{cH})} }
\def\CZero{{\tx{C}_0} }
\def\COne{{\tx{C}_1} }
\def\CTwo{{\tx{C}_2} }
\def\CThree{{\tx{C}_3} }
\def\CFour{{\tx{C}_4} }
\def\nnint{non-negative integer}

\def\bpar#1{\smallskip\smallskip\paragraph*{\textbf{#1}}--~}
\def\ipar#1{\smallskip\smallskip\paragraph*{\textbf{\textit{#1}}}--~}
\def\bparNoSkip#1{\paragraph*{\textbf{#1}}--~}
\def\iparNoSkip#1{\paragraph*{\textit{#1}}--~}
\def\tre{\tk{}'s radial equation}
\def\trp{the radial problem}

%% file: foo-endmatter.tex
\newpage
\phantomsection\label{em:start}
\section*{End Matter}
\ipar{Regular weights in the oblique basis}
The \SL{} weight of $\mathcal{O}_\beta$ (\ceqn{e4}), derived in \sm{}, is separable, $\lambda_\beta = \lambda^{(\xi)}_\beta\,\lambda^{(x)}_\beta$, with
\begin{subequations}
\label{em:lam}
\begin{align}
      \lambda^{(\xi)}_\beta &= \xi^{-s+iam/\delta-2i\omega_\beta(1+1/\delta)}
      \\ \nonumber
      &\quad \times (1-\xi)^{2s-4i\omega_\beta} \, e^{4i\delta\omega_\beta/(1-\xi)} \; ,
      \\
      \lambda^{(x)}_\beta &= x^{|m-s|} \, (1-x)^{|m+s|} \, e^{4a\omega_\beta x} \; .
\end{align}
\end{subequations}
Since $\mathrm{Re}(4i\delta\omega_\beta) = -4\delta\,\mathrm{Im}\,\omega_\beta > 0$ for every \qnm{}, the essential singularity at $\xi=1$ makes $\lambda_\beta$ diverge at spatial infinity.
\par In $\mathbb{E}$, all derivatives in $\mathscr{L}^a_{\;b}$ (\ceqn{e10b}) are contained in $e^a_1 e_{b0}(\mathcal{L}_0+\rho_b\mathcal{L}_1)$, with $\rho_b \equiv e_{b1}/e_{b0}$.
A \SL{} weight is set by the ratios of first- to second-derivative coefficients (\sm{}), and so is unaffected by the prefactor $e^a_1 e_{b0}$ and by the multiplicative term $e^a_0 e_{b1}\sigma$; it therefore depends on $b$, but not on $a$.
By \eqn{e2}, $\mathcal{L}_0+\rho_b\mathcal{L}_1$ has the derivative coefficients of $\mathcal{O}_\beta$ with $-i\omega_\beta \rightarrow \rho_b$, so its weight is \eqn{em:lam} with $\omega_\beta \rightarrow i\rho_b$, which is \eqn{e11}.
The \qnm{} frequency in $\lambda_\beta$ is thus replaced by a constant that is chosen freely through the basis.
For $e_{b0}=0$, as for $b=1$ in \eqn{e12}, $\mathscr{L}^a_{\;b}$ has no second derivatives; only $\lambda^{(\mathbb{E})}_0$ is used.
\par Since $a$, $m$ and $\delta$ are real, near the horizon
\begin{align}
      \label{sm:E-hor}
      |\lambda^{(\xi)}_b| \; \propto \; \xi^{\, -s + 2(1+1/\delta)\,\mathrm{Re}\,\rho_b} \; , \;\; \xi \rightarrow 0 \; .
\end{align}
Near spatial infinity, $e^{-4\delta\rho_b/(1-\xi)}$ dominates any power of $1-\xi$ unless $\mathrm{Re}\,\rho_b = 0$, while $\mathrm{Im}\,\rho_b$ contributes only phases.
Thus, $\lambda^{(\xi)}_b$ vanishes at both boundaries if
\begin{align}
      \label{sm:E-cond}
      \mathrm{Re}\,\rho_b \; > \; \max\!\left( 0 , \, \frac{s\,\delta}{2+2\delta} \right) \; .
\end{align}
In the canonical basis ($\rho_b=0$), $|\lambda^{(\xi)}_b|$ instead behaves as $\xi^{-s}$ and $(1-\xi)^{2s}$, and so diverges at one boundary for $s\neq0$~\cite{Leaver:1986JMP,London:2023aeo}; for $\lambda_\beta$, $\mathrm{Re}\,\rho_b \rightarrow \mathrm{Im}\,\omega_\beta < 0$, and \eqn{sm:E-cond} fails at spatial infinity.
For \eqn{e12}, $\mathrm{Re}\,\rho_0 = |s|$, and since $\delta/(2+2\delta) \leq 1/4$ for $|a|<1$, \eqn{sm:E-cond} holds for all $s\neq0$.
The simpler choice $e_{01} = 1 + i\pi K$ also satisfies \eqn{sm:E-cond} for $|s|\leq2$.
\ipar{Spectral implementation}
Applying \gs{} to the monomials, with the bilinear (unconjugated) products of \eqn{e13}, yields polynomials $J_k(x)$ and $P_n(\xi)$ that are orthonormal under $\lambda^{(x)}_0$ and $\lambda^{(\xi)}_0$, respectively~\cite{London:2023aeo,London:2023idh,Foucoin:2026dcr}; their normalization constants are complex, and the construction proceeds provided that no polynomial has vanishing norm.
We write \eqn{e10b} as
\begin{align}
      \label{sm:Lab-sep}
      \mathscr{L}^a_{\;b} = e^a_0\,e_{b1}\,\sigma + e^a_1\,\mathcal{L}_b \; , \;\; \mathcal{L}_b \equiv e_{b0}\,\mathcal{L}_0 + e_{b1}\,\mathcal{L}_1 \; .
\end{align}
$\mathcal{L}_b$ has no mixed derivatives, and so $\mathcal{L}_b = \mathcal{L}^{(\xi)}_b + \mathcal{L}^{(x)}_b$, with $\mathcal{L}^{(\xi)}_b$ ($\mathcal{L}^{(x)}_b$) acting only on $\xi$ ($x$) (explicit forms in \sm{}).
Since $\lambda^{(\mathbb{E})}_0 = \lambda^{(\xi)}_0\lambda^{(x)}_0$, the matrix elements of \eqn{e15} reduce to products of the one-dimensional integrals
\begin{subequations}
\label{sm:Lb-mat}
\begin{align}
      \label{sm:Lb-mat-xi}
      \mathcal{A}_{b}{}^{n'}_{\;n} \; &= \; \int_0^1 P_{n'}\,\big(\mathcal{L}^{(\xi)}_b\,P_n\big)\,\lambda^{(\xi)}_0 \, d\xi \; ,
      \\ \label{sm:Lb-mat-x}
      \mathcal{B}_{b}{}^{k'}_{\;k} \; &= \; \int_0^1 J_{k'}\,\big(\mathcal{L}^{(x)}_b\,J_k\big)\,\lambda^{(x)}_0 \, dx \; ,
      \\ \label{sm:X-mat}
      \mathcal{X}^{n'}_{\;n} \; &= \; \int_0^1 P_{n'}\,\xi\,P_n\,\lambda^{(\xi)}_0 \, d\xi \; .
\end{align}
\end{subequations}
With $\mu=(k',n',p')$, $\nu=(k,n,p)$, and $\sigma=c_{13}(c_{14}+\xi)$ (\sm{}),
\begin{subequations}
\label{sm:LS-el}
\begin{align}
      \label{sm:L-el}
      \mathscr{L}^{\mu}_{\;\nu} \; &= \; e^{p'}_0\,e_{p1}\,\Sigma^{k'n'}_{\;kn} + e^{p'}_1 \big( \delta^{k'}_{k}\,\mathcal{A}_{p}{}^{n'}_{\;n} + \delta^{n'}_{n}\,\mathcal{B}_{p}{}^{k'}_{\;k} \big) \, ,
      \\ \label{sm:S-el}
      S^{\mu}_{\;\nu} \; &= \; \delta^{p'}_{p}\,\Sigma^{k'n'}_{\;kn} \, , \;\;
      \Sigma^{k'n'}_{\;kn} = c_{13}\,\delta^{k'}_{k} \big( c_{14}\,\delta^{n'}_{n} + \mathcal{X}^{n'}_{\;n} \big) .
\end{align}
\end{subequations}
Multiplication by $\xi$, $\mathcal{L}^{(\xi)}_b$ and $\mathcal{L}^{(x)}_b$ each raise polynomial degree by at most one, so each matrix in \eqn{sm:Lb-mat} has at most one band below its diagonal; bands above the first super-diagonal vanish where the operator is formally symmetric under the weight used.
Thus, $\mathcal{X}$, $\mathcal{A}_0$, $\mathcal{B}_0$ and $\mathcal{B}_1$ are tridiagonal, while $\mathcal{A}_1$ is upper-triangular with one lower band, which gives the structure of \eqn{e15} stated in the main text (\sm{}).
\par All matrix elements are computed exactly from the monomial moments of $\lambda^{(\xi)}_0$ and $\lambda^{(x)}_0$, at $64$-digit precision ($128$ digits for the right panel of \fig{fig1}), using \texttt{mpmath}~\cite{mpmath} as implemented in \texttt{positive}~\cite{positive:2020}; \eqn{e15} is then solved in floating-point precision with \texttt{NumPy} and \texttt{SciPy}~\cite{2020NumPy-Array,2020SciPy-NMeth}.
\par Any truncation of \eqn{e15} yields spurious eigenvalues (spectral pollution), and a discretization of the continuous spectrum along a branch cut, which can hide \qnm{s} that lie behind it~\cite{Davies2003math2145D,Lewin2008arXiv0812.2153L,BOULTON20161,Petropoulou:2014eug,London:2023idh}.
To separate \qnm{s} from spurious eigenvalues, for a truncation with $N_k$ angular and $N_n$ radial polynomials, we also solve \eqn{e15} with $N_k-1$ angular and $N_n-1$ radial polynomials.
Each eigenvalue, $\omega$, is matched to the nearest eigenvalue, $\omega'$, of the smaller problem; eigenvalues whose relative residuals, $|\omega'-\omega|/|\omega|$, lie in the lowest of four equal-width bins of the residual histogram are kept, and of these we retain the largest cluster of neighboring eigenvalues, which removes isolated spurious ones~\cite{Petropoulou:2014eug,BOULTON20161,London:2023idh,Chung:2023wkd}.
\par This truncation test alone is not sufficient, as eigenvalues on the branch cut can pass it.
Since $K$ enters $\lambda^{(\xi)}_0$ only through the complex phases of \eqns{e11c}{e11d}, it plays a role similar to the complexification of $r$~\cite{Leung:PhysRevA.49.3057,Chen:2025sbz}.
For $K=0$, the cut lies along the negative imaginary axis, while for $K=+1$ ($-1$) it moves into the right (left) half of the complex frequency plane, leaving the retrograde (prograde) \qnm{s}, and the region just behind the negative imaginary axis, free of spurious eigenvalues (\sm{})~\cite{Leung:2003eq,Chen:2023ese}.
We therefore combine the eigenvalues that pass the test for $K>0$ and for $K<0$, taking each family from the spectrum in which the cut has moved away from it.
For the right panel of \fig{fig1}, we use the complex-conjugate pair $e_{01} = -(\sqrt{N_k N_n}/4 + 10^{-4}) \mp 2.5\,i$, \textit{i.e.} $K=\mp2.5/\pi$, with $N_k=16$, $N_n=28$, and $128$-digit precision.
Since $\mathrm{Re}\,e_{01}<0$, $\lambda^{(\xi)}_0$ is then not regular at the horizon (\ceqn{sm:E-hor}); nevertheless, we find that this choice minimizes spectral pollution.
\begin{figure}[tb]
      \includegraphics[width=0.8\columnwidth]{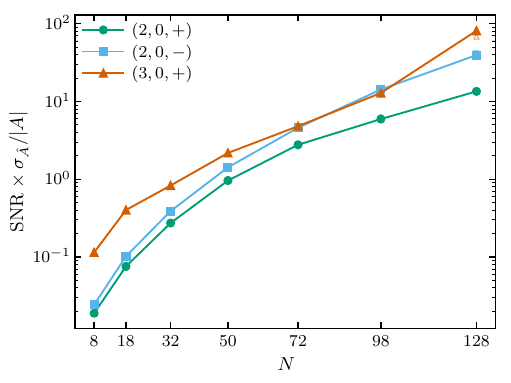}
      \caption{
      Noise amplification of QNM projection versus truncation size, $N=2N_s^2$, for the modes in the right panel of \fig{fig2}: the product of each mode's SNR and the relative spread of its recovered amplitudes, for each $(2,0,+)$ $\mathrm{SNR}\geq100$ (open markers), and its median (filled markers).
      Over this range, the spread scales as $\mathrm{SNR}^{-1}$, so the product depends only on $N$.
      }
      \label{em:fig-Ndep}
\end{figure}
\ipar{Injection-recovery experiments}
The mock data, $\ket{\vec{d}}$, are superpositions of $\vec{y}_\alpha$, \textit{i.e.} of $y_\alpha$ and $\dot{y}_\alpha$, for $a=0.7$, $s=-2$ and $m=2$.
Each $y_\alpha$ is the product of a spheroidal harmonic and a radial function, both computed with Leaver's method~\cite{leaver85} using \texttt{positive}~\cite{positive:2020}, and is normalized such that $\frac{1+|\omega_\alpha|}{2N_\mathrm{g}}\sum_{j=1}^{N_\mathrm{g}}|y_\alpha(\mathbf{x}_j)|=1$ on a regular grid of $N_\mathrm{g}$ points ($10^3$ radial by $10^3$ angular).
To each component of $\ket{\vec{d}}$ we add, independently at each grid point, complex noise $A_j e^{i\phi_j}$, with $A_j \sim \mathcal{N}(0,\sigma_{(N)}^2)$ and $\phi_j \sim \mathcal{U}[0,2\pi)$.
We define
\begin{align}
      \label{eq:snr}
      \mathrm{SNR} = \frac{1+|\omega_\alpha|}{2N_\mathrm{g}\,\sigma_{(N)}} \sum_{j=1}^{N_\mathrm{g}} \left| A_\alpha \, y_\alpha(\mathbf{x}_j) \right| = \frac{|A_\alpha|}{\sigma_{(N)}} \; ,
\end{align}
the grid average of the signal over both components of $\vec{y}_\alpha$ (as $|\dot{y}_\alpha|=|\omega_\alpha|\,|y_\alpha|$), relative to the noise.
This is a per-grid-point SNR: since \eqn{e19} integrates over all $N_\mathrm{g}$ points, the noise in a recovered amplitude is suppressed by a factor of order $N_\mathrm{g}^{-1/2}$, up to a factor set by the norm of the dual, so modes with $\mathrm{SNR}<1$ can still be recovered (\fig{fig2}, left).
\par To evaluate \eqn{e19}, we use $K=0$, compute $\hat{T}$ (\ceqn{e16}) by integrating $\vec{\varphi}^{\,\alpha}$ against $\vec{y}_\beta$ with the trapezoidal rule (Simpson's rule gives indistinguishable results), and obtain the duals from its inverse transpose (\ceqn{e17}); the amplitudes, $\braket{\vec{z}^{\,\alpha}}{\vec{d}}$, follow by the same quadrature.
All of this is done in double precision: for $N=16$, $\hat{T}$ has a condition number of $\sim10^5$-$10^6$, and one extraction takes $23\,$ms on a single CPU core.
\par The left panel of \fig{fig2} uses $N=16$ and $10^3$ noise realizations per noise level; recovered amplitudes and phases are tabulated in \sm{}, with analogous overtone experiments.
For its right panel, and for \fig{em:fig-Ndep}, we use $N=2N_s^2$, where $N_s\in\{2,\dots,8\}$ is the number of angular and of radial polynomials used with each $\vec{e}_p$, and $\mathrm{SNR}\in\{10,30,100,300,10^3,3\times10^3,10^4\}$, each with $10^3$ noise realizations; the SNR values are those of the $(2,0,+)$ mode.
All modes experience the same noise, of standard deviation $\sigma_{(N)}=|A_{20+}|/\mathrm{SNR}$, and each mode's SNR follows from its own amplitude (\ceqn{eq:snr}), so the $(2,0,-)$ and $(3,0,+)$ modes have one half and one quarter of the stated value.
For $\mathrm{SNR}\gtrsim100$, the spread of recovered amplitudes, $\sigma_{\hat{A}}$, scales as $\mathrm{SNR}^{-1}$ for every $N$, so $\mathrm{SNR}\times\sigma_{\hat{A}}/|A|$ measures how strongly projection amplifies noise.
\Fig{em:fig-Ndep} shows that this factor grows by nearly three orders of magnitude from $N=8$ to $N=128$, consistent with the growth of the truncated duals (\ceqn{e20}).
We find no round-off floor over this range, so the loss of precision at large $N$ is due to noise amplification by the duals, not to inverting $\hat{T}$ in double precision.
This dependence of the duals on truncation size is shared by those defined in Refs.~\cite{Besson2025,Besson:2026aog}, and so we expect finite-basis regularization to apply there too.

%% file: foo-supplement.tex
\setcounter{secnumdepth}{1}
\setcounter{section}{0}
\renewcommand{\thesection}{S\arabic{section}}
\setcounter{topnumber}{1}
\setcounter{bottomnumber}{1}
\setcounter{totalnumber}{2}
\setcounter{dbltopnumber}{1}
\renewcommand{\topfraction}{0.7}
\renewcommand{\bottomfraction}{0.5}
\renewcommand{\textfraction}{0.2}
\renewcommand{\floatpagefraction}{0.6}
\renewcommand{\dblfloatpagefraction}{0.6}
\setlength{\floatsep}{18pt plus 4pt minus 4pt}
\setlength{\textfloatsep}{24pt plus 4pt minus 4pt}
\setlength{\intextsep}{18pt plus 4pt minus 4pt}
\setlength{\dblfloatsep}{18pt plus 4pt minus 4pt}
\setlength{\dbltextfloatsep}{24pt plus 4pt minus 4pt}
\section{Overview}
\label{sm:overview}
This Supplemental Material is organized as follows.
In Sec.~\ref{sm:operators}, we derive \eqn{e2} from \tk{'s} equation, and state $\mathcal{L}_0$, $\mathcal{L}_1$ and $\sigma$ explicitly.
There, the black hole mass, $M$, is retained throughout, so that the factors of $M$ in \eqn{e2} and in the constants $\tx{c}_0$-$\tx{c}_{14}$ are explicit.
In all subsequent sections, we use units in which $M=1$, as in the main text.
In Sec.~\ref{sm:weight}, we derive the frequency-dependent \SL{} weight, $\lambda_\beta$, of \eqn{e4}.
In Sec.~\ref{sm:M}, we show that $\hat{M}$ of \eqn{e8} symmetrizes $\L$, and that the eigenvectors of $\L$ and $\L^\mathsf{T}$ are biorthogonal; here, $\hat{M}$ is an operator, and is not to be confused with the mass.
In Sec.~\ref{sm:gaussian}, we show that double-sided Gaussian regularization recovers \qnm{} orthogonality from integrals over the real line, for Schwarzschild and Kerr.
In Sec.~\ref{sm:spectral}, we give further details of the spectral implementation, and of the mitigation of spectral pollution.
Lastly, in Sec.~\ref{sm:injection}, we give the configurations and results of the injection-recovery experiments shown in the left panel of \fig{fig2} and in \fig{sm:fig-ot}.
The weight functions in the oblique basis, $\mathbb{E}$, the spectral implementation, and the injection-recovery method are described in End Matter.
\section{Explicit forms of $\mathcal{L}_0$, $\mathcal{L}_1$ and $\sigma$}
\label{sm:operators}
{
\bpar{Teukolsky's operator in Boyer-Lindquist coordinates.}
In Boyer-Lindquist coordinates, $(t,r,\theta,\phi)$, a perturbation of spin weight $s$ with time and azimuthal dependence $e^{-i\omega_\alpha t + i m \phi}$ is $\psi_\alpha(r,\theta)\,e^{-i\omega_\alpha t + i m \phi}$, where $\psi_\alpha$ satisfies \tk{'s} $t$-$\phi$-independent equation, $\mathcal{T}_\alpha\,\psi_\alpha=0$~\cite{Teukolsky:1973ha}.
Unlike $\mathcal{O}_\alpha$ in \eqn{e2}, $\mathcal{T}_\alpha$ is the $t$-$\phi$-independent \tk{} operator for which the \qnm{} boundary conditions have yet to be imposed.
It is defined by setting $\partial_t \rightarrow -i\omega_\alpha$ and $\partial_\phi \rightarrow i m$ in the source-free master equation of Ref.~\cite{Teukolsky:1973ha}, and reversing its overall sign so that the second-derivative terms are positive,
\begin{subequations}
\label{sm:T}
\begin{align}
      \mathcal{T}_\alpha \; &= \; \Delta^{-s}\,\partial_r\!\left(\Delta^{s+1}\,\partial_r\right)
      + \frac{1}{\sin\theta}\,\partial_\theta\!\left(\sin\theta\,\partial_\theta\right)
      \\ \nonumber
      &\quad + \omega_\alpha^2\left[\frac{(r^2+a^2)^2}{\Delta} - a^2\sin^2\theta\right]
      - \frac{4 M a m r\,\omega_\alpha}{\Delta}
      \\ \nonumber
      &\quad + m^2\left[\frac{a^2}{\Delta} - \frac{1}{\sin^2\theta}\right]
      \\ \nonumber
      &\quad + 2 i s m\left[\frac{a(r-M)}{\Delta} + \frac{i\cos\theta}{\sin^2\theta}\right]
      \\ \nonumber
      &\quad - 2 i s\,\omega_\alpha\left[\frac{M(r^2-a^2)}{\Delta} - r - i a\cos\theta\right]
      \\ \nonumber
      &\quad + s - s^2\cot^2\theta \; ,
      \\
      \Delta \; &= \; r^2 - 2Mr + a^2 \; = \; (r-r_+)(r-r_-) \; .
\end{align}
\end{subequations}
For $s=-2$, $\psi_\alpha$ is related to the Weyl scalar $\psi_4$ in the Kinnersley tetrad by $\psi_\alpha = (r-i a\cos\theta)^4\,\psi_4$~\cite{Teukolsky:1973ha}.
With $\psi_\alpha = R(r)\,S(\theta)$, \eqn{sm:T} separates into \tk{'s} radial and angular equations, whose separation constants cancel in the sum of \eqn{sm:T}.
\bpar{Frobenius rescaling.}
We write $\psi_\alpha = \eta\, y_\alpha$, where, with $u=\cos\theta$ and $\xi$ given by \eqn{e3},
\begin{subequations}
\label{sm:eta}
\begin{align}
      u \; &= \; \cos \theta 
      \\
      \eta \; &= \; e^{a u \omega_\alpha} (1-u)^{|m+s|/2} (1+u)^{|m-s|/2}
      \\ \nonumber
      &\quad \times e^{2 i \delta \omega_\alpha/(1-\xi)} (1-\xi)^{1+2 s-2 i M \omega_\alpha}
      \\ \nonumber
      &\quad \times \xi^{\, -s+i a m/(2 \delta)-i M \omega_\alpha (1+M/\delta)} \; ,
\end{align}
\end{subequations}
where
\begin{align}
      \label{sm:delta}
      \delta \; = \; \sqrt{M^2-a^2} \;\; \text{ and } \;\; r_\pm \; = \; M\pm\delta \; .
\end{align}
Each factor of $\eta$ encodes the leading behavior of $\psi_\alpha$ at a boundary of the domain.
At the poles, $u=\pm1$, the factors
\begin{align}
      \label{sm:eta-poles}
      \psi_\alpha \; \propto \; (1\mp u)^{|m\pm s|/2}
\end{align}
are the regular behaviors of the spin-weighted spheroidal harmonics~\cite{leaver85}.
At spatial infinity, $\xi=1$, we use
\begin{align}
      \label{sm:xi-r}
      1-\xi \; = \; \frac{2\delta}{r-r_-} \; ,
\end{align}
so that, as $r\rightarrow\infty$,
\begin{align}
      \label{sm:eta-inf}
      e^{2 i \delta \omega_\alpha/(1-\xi)}\,(1-\xi)^{1+2s-2iM\omega_\alpha} \; \propto \; e^{i\omega_\alpha r}\,r^{-1-2s+2iM\omega_\alpha} \; ,
\end{align}
which is the outgoing behavior~\cite{Teukolsky:1973ha,leaver85}.
At the horizon, $\xi=0$, the exponent of $\xi$ in \eqn{sm:eta} may be written as
\begin{align}
      \label{sm:eta-hor}
      \begin{split}
      &-s+\frac{i a m}{2 \delta}-i M \omega_\alpha \left(1+\frac{M}{\delta}\right)
      \\
      &\qquad = \; -s-i\,\frac{2Mr_+\omega_\alpha - a m}{r_+-r_-} \; ,
      \end{split}
\end{align}
which corresponds to ingoing behavior~\cite{Teukolsky:1973ha,leaver85}.
Lastly, the factor $e^{a u \omega_\alpha}$ removes the $(a\omega_\alpha)^2 u^2$ term from \tk{'s} angular operator~\cite{leaver85}.
The remaining function, $y_\alpha$, is therefore regular on the closed domain $\xi,x\in[0,1]$, and satisfies \eqn{e1} with
\begin{align}
      \label{sm:O-T}
      \mathcal{O}_\alpha \; = \; \eta^{-1}\,\mathcal{T}_\alpha\,\eta
\end{align}
taking the form of \eqn{e2}.
In hyperboloidal coordinates adapted to the \qnm{} boundary conditions, the radial factors of $\eta$ are absorbed by the slicing itself, so that the numerical field on such a slice is, radially, $y_\alpha$ rather than $\psi_\alpha$~\cite{PanossoMacedo:2019npm,Ripley:2022ypi,London:2026bpv,London:2026nmz}; the data in \eqn{e19} therefore require no mode-dependent rescaling in $\xi$.
\bpar{Explicit operators.}
In this section, $M$ is retained, so that $\mathcal{L}_1$ and $\sigma$ multiply powers of the dimensionless frequency, $M\omega_\alpha$, and \eqn{e2} reads
\begin{align}
      \label{sm:e2M}
      \mathcal{O}_\alpha = \mathcal{L}_0 + (-iM\omega_\alpha)\,\mathcal{L}_1 - (-iM\omega_\alpha)^2\,\sigma \; .
\end{align}
\Eqn{sm:e2M} is equal to $\eta^{-1}\,\mathcal{T}_\alpha\,\eta$, with $\mathcal{T}_\alpha$ and $\eta$ given by \eqns{sm:T}{sm:eta} in dimensionful form.
In terms of $\xi$ and $x$ of \eqn{e3}, the operators in \eqn{sm:e2M} are
\begin{subequations}
\label{sm:L}
\begin{align}
      x \; &= \; {(1+u)}/{2} 
      \\
      \mathcal{L}_0 \; &= \; \left[c_0+c_1 (1-\xi)\right] 
      \\ \nonumber
      &\quad + \left[c_2 (1-\xi)+c_3 (1-\xi)^2\right] \partial_\xi
      \\ \nonumber
      &\quad + (c_4+c_5 x)\, \partial_x + \xi (1-\xi)^2\, \partial_\xi^2
      \\ \nonumber
      &\quad + x(1-x)\, \partial_x^2
      \\
      \mathcal{L}_1 \; &= \; \left[c_6+c_7 x+c_8 (1-\xi)\right]
      \\ \nonumber
      &\quad + \left[c_{10}+c_{11} (1-\xi)+c_{12} (1-\xi)^2\right] \partial_\xi
      \\ \nonumber
      &\quad + c_9\, x(1-x)\, \partial_x
      \\ 
      \sigma \; &= \; c_{13} (c_{14}+\xi ) \; ,
\end{align}
\end{subequations}
where the constants $\tx{c}_0$-$\tx{c}_{14}$ depend only on $M$, $a$, $s$ and $m$, and are given by \eqns{sm:c}{sm:f}.
The constants $\delta$, $l_0$ and $l_1$ are defined as
\begin{subequations}
\label{sm:c}
\begin{align}
      \delta \; &= \; \sqrt{M^2-a^2} \;,
      \\
      l_0 \; &= \; (|m-s|+|m+s|)/2 \;,
      \\
      l_1 \; &= \; (|m-s|-|m+s|)/2 \; .
\end{align}
\end{subequations}
Constants appearing in $\mcL_0$ are
\begin{subequations}
\label{sm:d}
\begin{align}
      c_0 \; &= \; -l_0-l_0^2+s+s^2 \;,
      \\
      c_1 \; &= \; -1-i a m/\delta-s \;,
      \\
      c_2 \; &= \; -2 (1+s) \;,
      \\
      c_3 \; &= \; 3+(i a m)/\delta+s \;,
      \\
      c_4 \; &= \; 1+l_0+l_1 \;,
      \\
      c_5 \; &= \; -2 (1+l_0) \;.
\end{align}
\end{subequations}
Constants appearing in $\mcL_1$ are
\begin{subequations}
\label{sm:e}
\begin{align}
      c_6 \; &= \; 2-2 \delta/M+4 s
            \\ \nonumber
            &\quad\quad\,+(2 i a (1+l_0+l_1-m+s))/M
      \\
      c_7 \; &= \; -4 i a (1+l_0+s)/M
      \\
      c_8 \; &= \; (-4 i a m-2 M)/\delta-2 (3+2 s)
      \\
      c_9 \; &= \; 4 i a/M
      \\
      c_{10} \; &= \; -4 \delta/M
      \\
      c_{11} \; &= \; -4+4 \delta/M
      \\
      c_{12} \; &= \; 6+2 M/\delta
\end{align}
\end{subequations}
Finally, the constants appearing in $\sigma$ are
\begin{subequations}
\label{sm:f}
\begin{align}
      c_{13} \; &= \; -8 ( 1 + M/\delta)
      \\
      c_{14} \; &= \; -1-\delta/M \; .
\end{align}
\end{subequations}
All constants are finite for sub-extremal spins, $|a|<M$ (\textit{i.e.} $\delta>0$).

\bpar{Structure of the operators.}
\Eqn{sm:L} makes explicit several properties used in the main text.
First, $\mathcal{L}_0$ is independent of $\omega_\alpha$ and separable, $\mathcal{L}_0 = \mathcal{L}_0^{(\xi)} + \mathcal{L}_0^{(x)}$.
Its angular part, $\mathcal{L}_0^{(x)} = x(1-x)\,\partial_x^2 + (c_4+c_5x)\,\partial_x$, is the hypergeometric operator with $c_4 = 1+|m-s|$, whose polynomial eigenfunctions are Jacobi polynomials~\cite{NIST:DLMF}.
Its radial part has a regular singular point at the horizon, $\xi=0$, and, due to the factor $(1-\xi)^2$ multiplying $\partial_\xi^2$, an irregular singular point at spatial infinity, $\xi=1$, as is characteristic of the confluent Heun equation~\cite{ronveaux1995heun,Fiziev:2010,Minucci:2024qrn}.
Second, the coupling between $\xi$ and $x$ enters only through $\mathcal{L}_1$, via the terms proportional to $c_7$ and $c_9$.
Both are proportional to $a$, so for $a=0$, $\mathcal{O}_\alpha$ separates in $\xi$ and $x$, as expected for Schwarzschild.
Third, the coefficients of all derivatives are polynomials in $\xi$ and $x$, of at most third degree in $\xi$ and second degree in $x$, which is what allows the polynomial bases of \eqn{e14} to yield banded matrix representations.
Finally, $\sigma$ depends only on $\xi$, and is linear in $\xi$.
Its single root, $\xi = -c_{14} = 1+\delta/M$, lies outside $[0,1]$ for $|a|<M$, so $\sigma$ does not vanish on the physical domain, and $\sigma^{-1}$, which appears in $\hat{M}$ of \eqn{e8}, is bounded there.
}

\FloatBarrier
\section{Frequency-dependent \SL{} weight, $\lambda_\beta$}
\label{sm:weight}
\bpar{The scalar product and the adjoint.}
{
The scalar product of \eqn{e4a} is a symmetric bilinear form: it involves no complex conjugation, and so, unlike an inner product, it is not conjugate-symmetric.
This allows $\mathcal{O}_\beta$ to be analyzed despite its complex-valued coefficients.
The adjoint of $\mathcal{O}_\beta$ is the operator $\mathcal{O}_\beta^\dagger$ for which $\langle f | \mathcal{O}_\beta \, g \rangle_\beta = \langle \mathcal{O}_\beta^\dagger f | g \rangle_\beta$, and \eqn{e4b} is the statement that $\mathcal{O}_\beta$ is formally self-adjoint, $\mathcal{O}_\beta = \mathcal{O}_\beta^\dagger$.
Here, ``formally'' means that boundary terms arising from integration by parts are set aside; their treatment, and hence the behavior of $\lambda_\beta$ at $\xi=0$ and $\xi=1$, is discussed below.
Our aim is to determine the weight, $\lambda_\beta$, for which this holds.
}
\bpar{Coefficient functions.}
{
Using \eqnsa{e2}{sm:L}, and letting $w \equiv -iM\omega_\beta$, we write $\mathcal{O}_\beta$ in terms of its coefficient functions,
\begin{align}
      \label{sm:Op}
      \mathcal{O}_\beta \; = \; p_0 + p_1^{(\xi)} \partial_\xi + p_2^{(\xi)} \partial_\xi^2 + p_1^{(x)} \partial_x + p_2^{(x)} \partial_x^2 \; ,
\end{align}
where
\begin{subequations}
\label{sm:p}
\begin{align}
      p_2^{(\xi)} \; &= \; \xi (1-\xi)^2
      \\
      p_1^{(\xi)} \; &= \; c_2 (1-\xi) + c_3 (1-\xi)^2
      \\ \nonumber
      &\quad + w \left[ c_{10} + c_{11} (1-\xi) + c_{12} (1-\xi)^2 \right]
      \\
      p_2^{(x)} \; &= \; x (1-x)
      \\
      p_1^{(x)} \; &= \; c_4 + c_5 x + w \, c_9 \, x (1-x)
      \\
      p_0 \; &= \; c_0 + c_1 (1-\xi)
      \\ \nonumber
      &\quad + w \left[ c_6 + c_7 x + c_8 (1-\xi) \right] - w^2 \sigma \; .
\end{align}
\end{subequations}
Two features of \eqn{sm:p} are central to what follows.
First, $\mathcal{O}_\beta$ has no mixed derivative, $\partial_\xi \partial_x$.
Second, the coefficients of $\partial_\xi$ and $\partial_\xi^2$ depend only on $\xi$, and those of $\partial_x$ and $\partial_x^2$ depend only on $x$; the coupling between $\xi$ and $x$ (via $c_7$) enters only through $p_0$.
}
\bpar{The \SL{} condition.}
{
Integrating by parts in $\xi$ and $x$ shows that $\mathcal{O}_\beta$ is formally self-adjoint under \eqn{e4} if $\lambda_\beta \mathcal{O}_\beta$ is in \SL{} form~(see \textit{e.g.} Ref.~\cite{Courant1954}),
\begin{subequations}
\label{sm:SL}
\begin{align}
      \label{sm:SL-a}
      \lambda_\beta \, \mathcal{O}_\beta \; &= \; \partial_\xi \big( \lambda_\beta \, p_2^{(\xi)} \, \partial_\xi \big) + \partial_x \big( \lambda_\beta \, p_2^{(x)} \, \partial_x \big) + \lambda_\beta \, p_0
      \\ \nonumber
      \; &= \; \lambda_\beta \, p_0 + \partial_\xi \big( \lambda_\beta \, p_2^{(\xi)} \big) \, \partial_\xi + \lambda_\beta \, p_2^{(\xi)} \, \partial_\xi^2
      \\ \label{sm:SL-b}
      &\quad + \partial_x \big( \lambda_\beta \, p_2^{(x)} \big) \, \partial_x + \lambda_\beta \, p_2^{(x)} \, \partial_x^2 \; .
\end{align}
\end{subequations}
In going from \eqn{sm:SL-a} to \eqn{sm:SL-b}, we have applied the product rule.
The second-derivative and zeroth-order terms of \eqn{sm:SL-b} agree with $\lambda_\beta$ times \eqn{sm:Op} for any $\lambda_\beta$.
For the first-derivative terms to agree, it must be that
\begin{subequations}
\label{sm:match}
\begin{align}
      \label{sm:match-xi}
      \partial_\xi \ln \lambda_\beta \; &= \; \big( p_2^{(\xi)} \big)^{-1} \big( p_1^{(\xi)} - \partial_\xi p_2^{(\xi)} \big) \; ,
      \\ \label{sm:match-x}
      \partial_x \ln \lambda_\beta \; &= \; \big( p_2^{(x)} \big)^{-1} \big( p_1^{(x)} - \partial_x p_2^{(x)} \big) \; .
\end{align}
\end{subequations}
Here we have expanded $\partial_\xi ( \lambda_\beta p_2^{(\xi)} ) = \lambda_\beta p_1^{(\xi)}$ and $\partial_x ( \lambda_\beta p_2^{(x)} ) = \lambda_\beta p_1^{(x)}$ using the product rule, and divided by $\lambda_\beta p_2^{(\xi)}$ and $\lambda_\beta p_2^{(x)}$, respectively.
By \eqn{sm:p}, the \rhs{} of \eqn{sm:match-xi} depends only on $\xi$, and that of \eqn{sm:match-x} depends only on $x$.
\Eqn{sm:match} is therefore solved by a separable weight,
\begin{align}
      \label{sm:lam-sep}
      \lambda_\beta(\xi,x) \; = \; \lambda_\beta^{(\xi)}(\xi) \; \lambda_\beta^{(x)}(x) \; ,
\end{align}
in which $\lambda_\beta^{(\xi)}$ is the \SL{} weight of \tk{'s} radial equation~\cite{London:2023aeo}, and $\lambda_\beta^{(x)}$ is that of \tk{'s} angular equation~\cite{London:2023aeo,London:2020uva}.
}
\bpar{A symmetrizing weight for $\mathcal{O}_\beta$.}
{
\Eqn{sm:match} is a pair of linear first-order equations for $\ln \lambda_\beta^{(\xi)}$ and $\ln \lambda_\beta^{(x)}$, with solutions
\begin{subequations}
\label{sm:lam-int}
\begin{align}
      \lambda_\beta^{(\xi)} \; &= \; \frac{1}{p_2^{(\xi)}(\xi)} \exp \! \left( \int^\xi \frac{p_1^{(\xi)}(\xi')}{p_2^{(\xi)}(\xi')} \, d\xi' \right)
      \\
      \lambda_\beta^{(x)} \; &= \; \frac{1}{p_2^{(x)}(x)} \exp \! \left( \int^x \frac{p_1^{(x)}(x')}{p_2^{(x)}(x')} \, dx' \right) \; .
\end{align}
\end{subequations}
In \eqn{sm:lam-int}, the integration constants have been chosen to be zero, as they only set the overall normalization of $\lambda_\beta$.
Evaluating the integrals using \eqn{sm:p} gives
\begin{subequations}
\label{sm:lam}
\begin{align}
      \label{sm:lam-xi}
      \lambda_\beta^{(\xi)} \; &= \; \xi^{b_0} \, (1-\xi)^{b_1} \, e^{b_2/(1-\xi)}
      \\ \label{sm:lam-x}
      \lambda_\beta^{(x)} \; &= \; x^{b_3} \, (1-x)^{b_4} \, e^{b_5 x} \; ,
\end{align}
\end{subequations}
where the shorthand constants are
\begin{subequations}
\label{sm:b}
\begin{align}
      b_0 \; &= \; c_2 + c_3 - 1 + w \, (c_{10} + c_{11} + c_{12})
      \\ \nonumber
      \; &= \; -s + i a m/\delta - 2 i M \omega_\beta (1 + M/\delta)
      \\
      b_1 \; &= \; -2 - c_2 - w \, (c_{10} + c_{11}) \; = \; 2 s - 4 i M \omega_\beta
      \\
      b_2 \; &= \; w \, c_{10} \; = \; 4 i \delta \, \omega_\beta
      \\
      b_3 \; &= \; c_4 - 1 \; = \; |m-s|
      \\
      b_4 \; &= \; -1 - c_4 - c_5 \; = \; |m+s|
      \\
      b_5 \; &= \; w \, c_9 \; = \; 4 a \, \omega_\beta \; .
\end{align}
\end{subequations}
\Eqns{sm:lam-sep}{sm:b} give $\lambda_\beta$ explicitly.
\Eqn{sm:lam-xi} has the form of Eq.~(25) of Ref.~\cite{London:2023aeo}, with $b_0$-$b_2$ in the role of $B_0$-$B_2$ there.
\Eqn{sm:lam-x} is a Jacobi weight, $x^{|m-s|}(1-x)^{|m+s|}$, modulated by $e^{4 a \omega_\beta x}$; it is bounded and non-vanishing on $(0,1)$, and for $a=0$ it reduces to the weight of the Jacobi polynomials noted below \eqn{sm:L}.
In contrast, $\lambda_\beta^{(\xi)}$ depends on $\omega_\beta$ through all three of $b_0$-$b_2$, and $e^{b_2/(1-\xi)}$ is essentially singular at $\xi=1$; this is the origin of the divergence of $\lambda_\beta$ noted in the main text.
}
\FloatBarrier
\section{Symmetrization of $\L$ by $\hat{M}$}
\label{sm:M}
\bpar{Equivalence of \eqn{e6} and \eqn{e8}.}
{
Applying $\hat{M}$ (\ceqn{e8}) to $\vec{y}_\alpha$ (\ceqn{e7b}) gives
\begin{align}
      \label{sm:My}
      \hat{M} \, \vec{y}_\alpha \; = \; \begin{bmatrix} -\sigma^{-1}\mathcal{L}_1 \, y_\alpha + \dot{y}_\alpha \\ y_\alpha \end{bmatrix} \; ,
\end{align}
and contracting with $\vec{y}_\beta^{\,\mathsf{T}} = (y_\beta \, , \, \dot{y}_\beta)$ gives
\begin{align}
      \label{sm:yMy}
      \vec{y}_\beta^{\,\mathsf{T}} \, \hat{M} \, \vec{y}_\alpha \; = \; y_\beta \left( -\sigma^{-1}\mathcal{L}_1 \, y_\alpha + \dot{y}_\alpha \right) + \dot{y}_\beta \, y_\alpha \; .
\end{align}
Multiplying by $\sigma$ and using $y_\beta \, \dot{y}_\alpha + \dot{y}_\beta \, y_\alpha = -i(\omega_\alpha + \omega_\beta) \, y_\beta \, y_\alpha$,
\begin{align}
      \label{sm:sigma-yMy}
      \sigma \, \vec{y}_\beta^{\,\mathsf{T}} \, \hat{M} \, \vec{y}_\alpha \; = \; -y_\beta \left[ \mathcal{L}_1 + i\sigma(\omega_\alpha + \omega_\beta) \right] y_\alpha \; .
\end{align}
Multiplying by $\lambda_\beta$ and integrating over $\xi$ and $x$ then gives
\begin{align}
      \label{sm:e8-e6}
      \begin{split}
      \langle \vec{y}_\beta | \sigma \hat{M} | \vec{y}_\alpha \rangle \; &= \; -\int_0^1 \!\! \int_0^1 \lambda_\beta \, y_\beta \, [\mathcal{L}_1 + i\sigma(\omega_\beta + \omega_\alpha)]
      \\
      &\qquad\qquad \times y_\alpha \, d\xi \, dx \; ,
      \end{split}
\end{align}
whose \rhs{} is minus the \lhs{} of \eqn{e6}.
Both are therefore proportional to $\delta_{\alpha\beta}$, and \eqnsa{e6}{e8} are equivalent.
}
\bpar{$\hat{M}$ as an isomorphism between eigenvectors of $\L$ and $\L^\mathsf{T}$.}
The positional transpose of $\L$ (\ceqn{e7a}) is
\begin{align}
      \label{sm:LT}
      \L^\mathsf{T} \; = \; \begin{bmatrix} 0 & \mathcal{L}_0 \\ \sigma & \mathcal{L}_1 \end{bmatrix} \; ,
\end{align}
and we denote the eigenvectors of the transposed problem by $\vec{z}_\alpha = (z_0, z_1)^\mathsf{T}$,
\begin{align}
      \label{sm:LT-eig}
      \L^\mathsf{T} \, \vec{z}_\alpha \; = \; -i\omega_\alpha \, \sigma \, \vec{z}_\alpha \; .
\end{align}
We now show that each $\vec{y}_\alpha$ corresponds to a single $\vec{z}_\alpha$, and vice versa.
Component-wise, \eqn{sm:LT-eig} reads
\begin{subequations}
\label{sm:LT-sys}
\begin{align}
      \label{sm:LT-sys-a}
      \mathcal{L}_0 \, z_1 \; &= \; -i\omega_\alpha \, \sigma \, z_0 \; ,
      \\ \label{sm:LT-sys-b}
      \sigma \, z_0 + \mathcal{L}_1 \, z_1 \; &= \; -i\omega_\alpha \, \sigma \, z_1 \; .
\end{align}
\end{subequations}
Solving \eqn{sm:LT-sys-a} for $\sigma \, z_0$, substituting into \eqn{sm:LT-sys-b}, and multiplying by $-i\omega_\alpha$ gives
\begin{align}
      \label{sm:LT-teuk}
      \mathcal{L}_0 \, z_1 + (-i\omega_\alpha) \, \mathcal{L}_1 \, z_1 - (-i\omega_\alpha)^2 \, \sigma \, z_1 \; = \; \mathcal{O}_\alpha \, z_1 \; = \; 0 \; .
\end{align}
That is, the transposed problem is again \tk{'s} equation (\ceqn{e1}), with \eqn{sm:LT-sys-b} in place of the constraint $\dot{y}_\alpha = -i\omega_\alpha \, y_\alpha$ (\ceqn{e7b}); $\L$ and $\L^\mathsf{T}$ are therefore different representations of the same physics.
Taking $z_1 = y_\alpha$, \eqn{sm:LT-sys-b} gives $z_0 = -\sigma^{-1}\mathcal{L}_1 \, y_\alpha + \dot{y}_\alpha$, which is the first component of $\hat{M}\,\vec{y}_\alpha$ (\ceqn{sm:My}).
Hence
\begin{subequations}
\label{sm:M-iso}
\begin{align}
      \label{sm:M-iso-a}
      \vec{z}_\alpha \; &= \; \hat{M} \, \vec{y}_\alpha \; , \;\; \text{and}
      \\ \label{sm:M-iso-b}
      \vec{y}_\alpha \; &= \; \hat{M}^{-1} \, \vec{z}_\alpha \; , \;\; \text{with} \;\; \hat{M}^{-1} \; = \; \begin{bmatrix} 0 & 1 \\ 1 & \sigma^{-1}\mathcal{L}_1 \end{bmatrix} \; ,
\end{align}
\end{subequations}
where $\hat{M}^{-1}\hat{M} = \hat{M}\hat{M}^{-1} = \hat{I}$ may be verified by direct multiplication.
Thus, $\hat{M}$ is an isomorphism between eigenvectors of $\L$ and $\L^\mathsf{T}$.
\bpar{$\hat{M}$ as a symmetrizer of $\L$.}
Substituting $\vec{z}_\alpha = \hat{M}\vec{y}_\alpha$ (\ceqn{sm:M-iso-a}) into \eqn{sm:LT-eig} gives $\L^\mathsf{T}\hat{M}\,\vec{y}_\alpha = -i\omega_\alpha \, \sigma \, \hat{M}\,\vec{y}_\alpha$.
Applying $\sigma\hat{M}^{-1}\sigma^{-1}$ from the left, and comparing with \eqn{e7a}, suggests that $\L = (\sigma\hat{M}\sigma^{-1})^{-1}\,\L^\mathsf{T}\hat{M}$.
Indeed, direct multiplication using \eqns{e7a}{e8} and \eqn{sm:LT} shows that, as an operator identity,
\begin{align}
      \label{sm:LTM}
      \L^\mathsf{T}\hat{M} \; = \; \sigma\hat{M}\sigma^{-1}\L \; = \; \begin{bmatrix} \mathcal{L}_0 & 0 \\ 0 & \sigma \end{bmatrix} \; .
\end{align}
The \rhs{} of \eqn{sm:LTM} is equal to its own positional transpose, and so $\hat{M}$ symmetrizes $\L$.
Since $\sigma^{-1}$ multiplies every element of $\L$, $(\sigma^{-1}\L)^\mathsf{T} = \sigma^{-1}\L^\mathsf{T}$, and so multiplying \eqn{sm:LTM} from the left by $\sigma^{-1}$ gives the intertwining relation
\begin{align}
      \label{sm:intertwine}
      \hat{M} \, (\sigma^{-1}\L) \; = \; (\sigma^{-1}\L)^\mathsf{T} \, \hat{M} \; ,
\end{align}
between the standard eigenvalue problem $\sigma^{-1}\L\,\vec{y}_\alpha = -i\omega_\alpha \, \vec{y}_\alpha$ and its positional transpose.
\bpar{Orthogonality from first-order reduction.}
Finally, we derive \eqn{e8} directly from the first-order problem, without recourse to \eqn{e6}.
Although $\mathcal{O}_\beta$ is symmetric (\ceqn{e4b}) under the $\lambda_\beta$-weighted scalar product (\ceqn{e4a}), $\lambda_\beta$ depends on $\omega_\beta$, and so do the adjoints of $\mathcal{L}_0$ and $\mathcal{L}_1$.
Without loss of generality, we write them as
\begin{subequations}
\label{sm:Ldag-R}
\begin{align}
      \label{sm:Ldag-R-a}
      \mathcal{L}_0^\dagger \; &= \; R_{00} + (-i\omega_\beta) \, R_{01} + (-i\omega_\beta)^2 \, R_{02} \; , \;\; \text{and}
      \\ \label{sm:Ldag-R-b}
      \mathcal{L}_1^\dagger \; &= \; R_{10} + (-i\omega_\beta) \, R_{11} \; ,
\end{align}
\end{subequations}
where the operators $R_{jk}$ collect the terms at each order in $-i\omega_\beta$.
Since $\sigma$ acts by multiplication, $\sigma^\dagger = \sigma$.
The symmetry of $\mathcal{O}_\beta$ (\textit{i.e.} $\mathcal{O}_\beta^\dagger = \mathcal{O}_\beta$) then constrains $R_{jk}$ order by order in $-i\omega_\beta$,
\begin{subequations}
\label{sm:Odag}
\begin{align}
      \nonumber
      &R_{00} + (-i\omega_\beta) \, (R_{01} + R_{10}) + (-i\omega_\beta)^2 \, (R_{02} + R_{11})
      \\ \label{sm:Odag-a}
      &\quad = \; \mathcal{L}_0 + (-i\omega_\beta) \, \mathcal{L}_1 \; ,
      \\ \label{sm:Odag-b}
      &R_{00} = \mathcal{L}_0 \; , \;\; R_{01} + R_{10} = \mathcal{L}_1 \; , \;\; R_{02} + R_{11} = 0 \; .
\end{align}
\end{subequations}
\Eqn{sm:Odag} is equivalent to the statement that $\mathcal{O}_\beta$ is symmetric under the $\lambda_\beta$-weighted scalar product (\ceqn{e4a}).
Applying these constraints to the adjoints (\ceqn{sm:Ldag-R}) gives
\begin{subequations}
\label{sm:Ldag}
\begin{align}
      \label{sm:Ldag-a}
      \mathcal{L}_0^\dagger \; &= \; \mathcal{L}_0 + (-i\omega_\beta) \, R_{01} + (-i\omega_\beta)^2 \, R_{02} \; , \;\; \text{and}
      \\ \label{sm:Ldag-b}
      \mathcal{L}_1^\dagger \; &= \; \mathcal{L}_1 - R_{01} - (-i\omega_\beta) \, R_{02} \; .
\end{align}
\end{subequations}
It follows that the adjoint of $\L$,
\begin{align}
      \label{sm:Ldag-mat}
      \L^\dagger \; = \; \begin{bmatrix} 0 & \mathcal{L}_0^\dagger \\ \sigma & \mathcal{L}_1^\dagger \end{bmatrix} \; ,
\end{align}
is not, in general, its positional transpose (\ceqn{sm:LT}).
However, $\L^\mathsf{T}$ does act as the adjoint of $\L$ on \qnm{s}.
\par To see this, we extend the scalar product (\ceqn{e4a}) to vector-valued functions of $\xi$ and $x$, $\vec{a} = (a_0, a_1)^\mathsf{T}$ and $\vec{b} = (b, \dot{b})^\mathsf{T}$,
\begin{align}
      \label{sm:vec-product}
      \langle \vec{a} | \vec{b} \rangle_\beta \; = \; \int_0^1 \!\! \int_0^1 \lambda_\beta \, \vec{a}^{\,\mathsf{T}} \, \vec{b} \, d\xi \, dx \; ,
\end{align}
of which \eqn{e8} is an example.
Using \eqn{e7a} and \eqn{sm:Ldag},
\begin{subequations}
\label{sm:aLb}
\begin{align}
      \nonumber
      &\langle \vec{a} | \L \, \vec{b} \rangle_\beta
      \\ \label{sm:aLb-a}
      &\quad = \; \int_0^1 \!\! \int_0^1 \lambda_\beta \left[ a_0 \, \sigma \, \dot{b} + a_1 \, (\mathcal{L}_0 \, b + \mathcal{L}_1 \, \dot{b}) \right] d\xi \, dx
      \\ \label{sm:aLb-b}
      &\quad = \; \int_0^1 \!\! \int_0^1 \lambda_\beta \left[ a_0 \, \sigma \, \dot{b} + b \, \mathcal{L}_0^\dagger \, a_1 + \dot{b} \, \mathcal{L}_1^\dagger \, a_1 \right] d\xi \, dx
      \\ \label{sm:aLb-c}
      &\quad = \; \int_0^1 \!\! \int_0^1 \lambda_\beta \bigg[ a_0 \, \sigma \, \dot{b} + b \, \mathcal{L}_0 \, a_1 + \dot{b} \, \mathcal{L}_1 \, a_1
      \\ \nonumber
      &\qquad + (-i\omega_\beta \, b - \dot{b}) \left( R_{01} + (-i\omega_\beta) \, R_{02} \right) a_1 \bigg] d\xi \, dx \; .
\end{align}
\end{subequations}
For \qnm{}-like $\vec{b}$, with $\dot{b} = -i\omega_\beta \, b$, the terms involving $R_{01}$ and $R_{02}$ do not contribute, as their prefactor, $(-i\omega_\beta \, b - \dot{b})$, is zero (\ceqn{sm:aLb-c}).
The remaining terms are those of $\vec{b}^{\,\mathsf{T}} \L^\mathsf{T} \vec{a}$, and so, although $\L^\dagger \neq \L^\mathsf{T}$,
\begin{align}
      \label{sm:LT-adj}
      \langle \vec{a} | \L \, \vec{b} \rangle_\beta  =  \langle \L^\dagger \vec{a} | \vec{b} \rangle_\beta  =  \langle \L^\mathsf{T} \vec{a} | \vec{b} \rangle_\beta \;\; \text{ if } \;\; \dot{b} = -i\omega_\beta \, b \; .
\end{align}
Taking $\vec{a} = \vec{z}_\alpha$ and $\vec{b} = \vec{y}_\beta$, evaluating $\langle \vec{z}_\alpha | \L \, \vec{y}_\beta \rangle_\beta$ directly (\ceqn{e7a}) gives $-i\omega_\beta \, \langle \vec{z}_\alpha | \sigma | \vec{y}_\beta \rangle_\beta$, whereas moving $\L$ onto $\vec{z}_\alpha$ (\ceqn{sm:LT-adj}) and using \eqn{sm:LT-eig} gives $-i\omega_\alpha \, \langle \vec{z}_\alpha | \sigma | \vec{y}_\beta \rangle_\beta$.
Subtracting the two gives
\begin{subequations}
\label{sm:biorth}
\begin{align}
      \label{sm:biorth-a}
      0 \; &= \; \langle \vec{z}_\alpha | \L \, \vec{y}_\beta \rangle_\beta - \langle \L^\mathsf{T} \vec{z}_\alpha | \vec{y}_\beta \rangle_\beta
      \\ \label{sm:biorth-b}
      &= \; -i(\omega_\beta - \omega_\alpha) \, \langle \vec{z}_\alpha | \sigma | \vec{y}_\beta \rangle_\beta \; .
\end{align}
\end{subequations}
Thus, for distinct frequencies ($\omega_\alpha \neq \omega_\beta$), the eigenvectors of $\L^\mathsf{T}$ are biorthogonal to those of $\L$ (\textit{i.e.} $\langle \vec{z}_\alpha | \sigma | \vec{y}_\beta \rangle_\beta = 0$).
With $\vec{z}_\alpha = \hat{M}\vec{y}_\alpha$ (\ceqn{sm:M-iso-a}), this is \eqn{e8}.

\FloatBarrier
\section{Double-sided Gaussian regularization}
\label{sm:gaussian}
Here we show that \qnm{} orthogonality (\ceqn{e8}) can be recovered from integrals at real $\xi$ and $x$ only, by multiplying the integrand by a Gaussian convergence factor and extrapolating to the limit in which that factor is unity.
The idea is classical: for decaying quantum states, Zel'dovich used the factor $e^{-\epsilon r^2}$ with real $\epsilon>0$, which yields the same values as a complex rotation of the radial coordinate~\cite{Hardy:1949,Zeldovich:1961,Gyarmati:1971jqj,Moiseyev:1998gjp}.
For black hole \qnm{s}, two modifications are needed: a second Gaussian acting at the horizon, and complex parameters.
As in the main text, $M=1$.
\bpar{The regulated scalar product.}
{
By \eqn{sm:e8-e6}, the integrand of \eqn{e8} is, pointwise, minus that of \eqn{e6}.
We multiply it by a kernel, $\mathcal{R}$, that depends only on $\xi$,
\begin{subequations}
\label{sm:g-reg}
\begin{align}
      \label{sm:g-I}
      I_{\beta\alpha}(\epsilon_1,\epsilon_0) &= -\int_0^1 \!\! \int_0^1 \mathcal{R} \, \lambda_\beta \, y_\beta \, [\mathcal{L}_1
      \\ \nonumber
      &\qquad\qquad + i\sigma(\omega_\beta+\omega_\alpha)] \, y_\alpha \, d\xi \, dx \; ,
      \\ \label{sm:g-K}
      \mathcal{R} &= \exp\!\big(-\epsilon_1 v^2 - \epsilon_0 \ln^2 \xi\big) \; ,
      \\ \label{sm:g-u}
      v &\equiv \frac{1}{1-\xi} = \frac{r-r_-}{r_+-r_-} \; ,
\end{align}
\end{subequations}
with complex $\epsilon_1$ and $\epsilon_0$, $\mathrm{Re}\,\epsilon_1>0$ and $\mathrm{Re}\,\epsilon_0\geq0$.
Since $v$ is linear in $r$, the first factor of $\mathcal{R}$ is a Gaussian in $r$; it acts only at spatial infinity ($\xi\rightarrow1$, $v\rightarrow\infty$), and tends to a constant at the horizon, where $v\rightarrow1$.
The second factor is a Gaussian in $t \equiv -\ln\xi$; it acts only at the horizon ($\xi\rightarrow0$, $t\rightarrow\infty$), and tends to unity at spatial infinity, where $\ln^2\xi \simeq 1/v^2 \rightarrow 0$.
For $\mathrm{Re}\,\epsilon_{1,0}>0$, \eqn{sm:g-I} is an ordinary convergent integral, and $\mathcal{R}\rightarrow1$ at every interior point as $\epsilon_1,\epsilon_0\rightarrow0$; the $x$-integral needs no regulator, since $\lambda^{(x)}_\beta$ is bounded (\ceqn{sm:lam-x}).
}
\bpar{The two divergences.}
{
By \eqn{sm:lam-xi}, $\lambda_\beta$ grows as $e^{b_2 v}$, up to a power of $v$, as $v\rightarrow\infty$, with $b_2 = 4i\delta\,\omega_\beta$ and $\mathrm{Re}\,b_2 = 4\delta\,|\mathrm{Im}\,\omega_\beta|>0$, while $y_\beta$ and $y_\alpha$ tend to constants.
At the horizon, $\lambda_\beta \simeq \xi^{b_0}$ multiplies a power series in $\xi$, and the term $\xi^{b_0+j}$ is integrable only if $\mathrm{Re}(b_0+1+j)>0$.
By \eqn{sm:b},
\begin{align}
      \label{sm:g-h}
      h_\beta &\equiv -(b_0+1)
      \\ \nonumber
      &= s - 1 + \frac{2r_+}{\delta}\Big[ |\mathrm{Im}\,\omega_\beta| + i\big(\mathrm{Re}\,\omega_\beta - m\Omega_H\big) \Big] \; ,
\end{align}
where $\Omega_H = a/(2r_+)$ is the angular velocity of the horizon.
Strongly damped modes ($\mathrm{Re}\,h_\beta\geq0$) therefore also diverge at the horizon, as a power law; for Schwarzschild with $s=-2$ and $\ell=m=2$, this occurs from $n=4$ on.
In $t$, each horizon power becomes an exponential, $\xi^{b_0+j}d\xi = e^{(h_\beta-j)t}dt$, and the horizon factor of $\mathcal{R}$ becomes $e^{-\epsilon_0 t^2}$.
The horizon is thus an exact copy of the far-end problem, with $v\rightarrow t$ and $b_2\rightarrow h_\beta-j$.
}
\bpar{A solvable model, and why the parameters are complex.}
{
Both ends are therefore described by the model integral
\begin{align}
      \nonumber
      F(b,\epsilon) &= \int_0^\infty e^{bz-\epsilon z^2} dz = \frac{1}{2}\sqrt{\frac{\pi}{\epsilon}} \, e^{b^2/4\epsilon} \, \mathrm{erfc}\!\Big(\!-\frac{b}{2\sqrt{\epsilon}}\Big)
      \\ \label{sm:g-F}
      &\simeq \sum_{k\geq0} \frac{(-1)^k(2k)!}{k!\,(-b)^{2k+1}} \, \epsilon^k \; + \; \sqrt{\frac{\pi}{\epsilon}} \, e^{b^2/4\epsilon} \; ,
\end{align}
where the second line follows from the large-argument expansion of $\mathrm{erfc}$~\cite{NIST:DLMF}.
The constant term of the power series, $-1/b$, is the analytic continuation of $\int_0^\infty e^{bz}dz$ from $\mathrm{Re}\,b<0$.
The second term, the \textit{saddle term}, comes from the complex saddle point $z=b/(2\epsilon)$, and has modulus $\sqrt{\pi/|\epsilon|}\,e^{-S}$, with suppression $S = -\frac{1}{4}\mathrm{Re}(b^2/\epsilon)$.
If $S>0$, it vanishes faster than any power of $\epsilon$ as $\epsilon\rightarrow0$ at fixed phase, and $F(b,\epsilon)\rightarrow-1/b$; if $S<0$, it diverges.
At spatial infinity, $b_2^2 = -16\delta^2\omega_\beta^2$, so the limit requires $\mathrm{Re}(\omega_\beta^2/\epsilon_1)>0$.
A real $\epsilon_1$ satisfies this only if $|\mathrm{Re}\,\omega_\beta|>|\mathrm{Im}\,\omega_\beta|$, which fails already for the Schwarzschild $n=2$ overtone.
A complex $\epsilon_1$ succeeds whenever $\mathrm{Re}\,\omega_\beta\neq0$, provided its phase lies in a window centered on $\arg(\pm\omega_\beta)$, with the sign chosen such that $\mathrm{Re}(\pm\omega_\beta)>0$; the kernel then becomes a chirp that follows the oscillation of the integrand.
The same holds for $\epsilon_0$, with a window set by $h_\beta$.
\par The price of regularization is cancellation.
On the real line, $|e^{bz-\epsilon z^2}|$ rises to a peak $e^{G}$, with $G = (\mathrm{Re}\,b)^2/(4\,\mathrm{Re}\,\epsilon)$, before the Gaussian cuts it off, so about $G/\ln10$ decimal digits cancel in an integral of order unity.
The ratio $G/S$ is smallest at the \textit{aligned} phase, $\arg\epsilon = \arg b \mp \pi/2$ (with the sign of $\mathrm{Im}\,b$), for which
\begin{align}
      \label{sm:g-GS}
      \frac{G}{S} = \bigg(\frac{\mathrm{Re}\,b}{\mathrm{Im}\,b}\bigg)^2 =
      \begin{cases}
            (\mathrm{Im}\,\omega_\beta/\mathrm{Re}\,\omega_\beta)^2 \, , & b = b_2
            \\
            (\mathrm{Re}\,h_\beta/\mathrm{Im}\,h_\beta)^2 \, , & b = h_\beta \; .
      \end{cases}
\end{align}
At spatial infinity, $G/S$ grows rapidly with overtone index: for Schwarzschild with $\ell=m=2$, from $0.057$ for $n=0$ to $50$ for $n=5$.
At the horizon, the denominator of \eqn{sm:g-GS} is proportional to $\mathrm{Re}\,\omega_\beta - m\Omega_H$, so the cost diverges at the superradiant (and extremal spin) threshold~\cite{Brito:2015oca}.
}
\bpar{The limit $\epsilon\rightarrow0$.}
{
Applying \eqn{sm:g-F} at each end suggests that
\begin{align}
      \label{sm:g-series}
      I_{\beta\alpha}(\epsilon_1,\epsilon_0) \simeq \sum_{k,l\geq0} C^{\beta\alpha}_{kl} \, \epsilon_1^k \epsilon_0^l + \mathcal{S}_\infty(\epsilon_1) + \mathcal{S}_0(\epsilon_0) \; ,
\end{align}
a double power series, whose constant term, $C^{\beta\alpha}_{00}$, is the analytically continued value of \eqn{e8}, plus one exponentially small saddle term per end~\cite{London:2023aeo}.
No fractional powers or logarithms of $\epsilon_{1,0}$ arise, because each divergence is exponential in its stretched variable.
\Eqn{sm:g-F} is exact for the model; for the full integrand, \eqn{sm:g-series} rests on applying the model at each end, and is supported numerically, but has not been proven.
The following, however, is exact.
The \SL{} property of $\lambda_\beta$ (\ceqn{sm:SL}) gives the pointwise identity $\partial_\xi(\lambda_\beta p_2^{(\xi)} W) + \partial_x(\cdots) = -i(\omega_\beta-\omega_\alpha)\,\lambda_\beta\,y_\beta[\mathcal{L}_1+i\sigma(\omega_\beta+\omega_\alpha)]y_\alpha$, with $W = y_\beta\partial_\xi y_\alpha - y_\alpha\partial_\xi y_\beta$.
Multiplying by $\mathcal{R}$ and integrating by parts gives, for $\beta\neq\alpha$,
\begin{align}
      \label{sm:g-id}
      I_{\beta\alpha}(\epsilon_1,\epsilon_0) = \frac{i}{\omega_\beta-\omega_\alpha}\int_0^1 \!\! \int_0^1 (\partial_\xi \mathcal{R}) \, \lambda_\beta \, p_2^{(\xi)} \, W \, d\xi \, dx \; ,
\end{align}
where $p_2^{(\xi)}\partial_\xi \mathcal{R}/\mathcal{R} = -2\epsilon_1\xi v - 2\epsilon_0(1-\xi)^2\ln\xi$.
Off-diagonal elements are therefore of the form $\epsilon_1V_1+\epsilon_0V_0$, and vanish linearly as the kernel is removed.
\Eqn{sm:g-id} is also a stringent check of every computed integral, since its integrand differs from that of \eqn{sm:g-I}.
\par To avoid a two-dimensional extrapolation, we set $\epsilon_0=\kappa\,\epsilon_1$, with complex $\kappa$ fixed per row such that both parameters are at their aligned phases with equal suppression, $S_0=S$; \eqn{sm:g-series} then becomes a power series in $\epsilon_1$ alone.
For each row, we compute $I_{\beta\alpha}$ for a ladder of kernels ($12$ for Schwarzschild, $20$ for Kerr), with $S$ spaced geometrically from a minimum at which the estimated saddle terms are negligible ($\leq10^{-18}$ and $\leq10^{-16}$, respectively).
For each element, we fit the ladder with least-squares polynomials in $\epsilon_1$ of degree $p=1,2,\dots$, whose constant terms give a sequence of estimates $I^{(p)}_{\beta\alpha}(0)$ of the $\epsilon_1\rightarrow0$ limit.
We adopt the estimate at the degree $p$ where the change $|I^{(p)}_{\beta\alpha}(0)-I^{(p-1)}_{\beta\alpha}(0)|$ is smallest, and quote as its error the larger of that change and the next, $|I^{(p+1)}_{\beta\alpha}(0)-I^{(p)}_{\beta\alpha}(0)|$ (akin to Richardson extrapolation)~\cite{Richardson:1911}.
}
\begin{figure*}[tbp]
      \includegraphics[width=\textwidth]{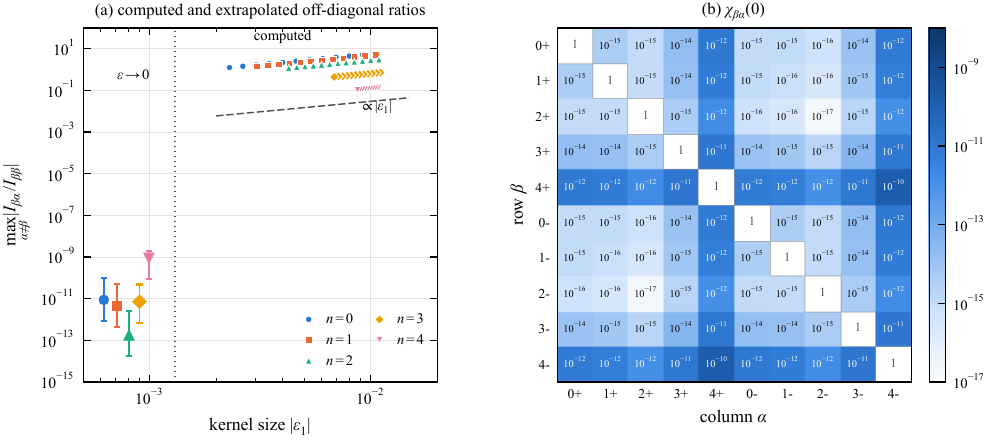}
      \caption{
      Double-sided Gaussian regularization for Schwarzschild with $s=-2$ and $\ell=m=2$; mode labels $n\pm$ denote $(2,n,\pm)$.
      (a) Largest off-diagonal ratio of each row, $\max_{\alpha\neq\beta}|I_{\beta\alpha}/I_{\beta\beta}|$, at the computed kernel sizes (right), which falls in proportion to $|\epsilon_1|$ (dashed), and its extrapolated value at $\epsilon\rightarrow0$, with error bars (left).
      (b) The extrapolated normalization-free measure, $\chi_{\beta\alpha}(0)$ (\ceqn{sm:g-chi}), for overtones $n\leq4$ and their mirror modes; each cell shows the order of magnitude, and the diagonal is $1$ by definition.
      }
      \label{sm:g-fig-schw}
\end{figure*}
\bpar{Numerical method.}
{
Every integral is evaluated from the integrand at real quadrature nodes: no integrand is expanded in powers of $\xi$, and no integral is analytically continued; the continued values are reached only through the limit $\epsilon_1\rightarrow0$.
The \qnm{} frequencies and radial functions are computed with Leaver's method~\cite{leaver85,Nollert:1993ho}, and the integral is split at $\xi=1/2$, with Gauss-Legendre panels in $v$ and in $t$, where the respective factors of $\mathcal{R}$ are Gaussian.
The working precision is $\max(G,G_0)/\ln10$ digits for the most expensive kernel, plus guard digits that cover power-law factors of the integrand.
For the Schwarzschild $n=4$ row, $G$ reaches $1920$, about $830$ digits cancel, and we used ball arithmetic at $964$ digits~\cite{Johansson:2017}.
Even so, the three most expensive of its $12$ kernels failed \eqn{sm:g-id} and were discarded ($160$ guard digits, rather than the $60$ allowed, would have been needed).
Rows $n\leq3$ required $435$ digits.
}
\begin{table}[tbp]
\caption{
Extrapolated orthogonality under double-sided Gaussian regularization: largest off-diagonal ratio of each row, $\max_{\alpha\neq\beta}|I_{\beta\alpha}/I_{\beta\beta}|$ at $\epsilon_1\rightarrow0$, its extrapolation error, and the working precision in digits.
Schwarzschild: $s=-2$, $\ell=m=2$, against $12$ columns ($n\leq5$, both senses).
Kerr: $a=0.9$, $s=-2$, $m=2$, against $24$ columns ($\ell=2,3$, $n\leq5$, both senses); rows are grouped by working precision, with the range over each group.
}
\label{sm:g-tab}
\begin{ruledtabular}
\begin{tabular}{lccc}
row(s) & max.\ ratio & error & digits \\
\hline
\multicolumn{4}{l}{\textit{Schwarzschild}} \\
$n=0$ & $8.8\times10^{-12}$ & $8.8\times10^{-11}$ & $435$ \\
$n=1$ & $4.5\times10^{-12}$ & $4.8\times10^{-11}$ & $435$ \\
$n=2$ & $1.7\times10^{-13}$ & $2.4\times10^{-12}$ & $435$ \\
$n=3$ & $7.1\times10^{-12}$ & $4.1\times10^{-11}$ & $435$ \\
$n=4$ & $9.3\times10^{-10}$ & $1.0\times10^{-9}$ & $964$ \\
\hline
\multicolumn{4}{l}{\textit{Kerr}, $a=0.9$} \\
$15$ rows$^{\,a}$ & $6\times10^{-18}$-$2\times10^{-10}$ & $\leq3.3\times10^{-9}$ & $294$ \\
$3$ rows$^{\,b}$ & $4\times10^{-12}$-$1\times10^{-8}$ & $\leq5.6\times10^{-8}$ & $506$ \\
$(2,5+)$ & $1.2\times10^{-8}$ & $3.3\times10^{-7}$ & $658$ \\
\end{tabular}
\end{ruledtabular}
\raggedright\footnotesize{$^a$\,$(2,n+)$ for $n\leq3$; $(3,n+)$ for $n\leq5$; $(2,n-)$ for $n\leq1$; $(3,n-)$ for $n\leq2$. $^b$\,$(2,2-)$, $(3,3-)$, $(3,4-)$.}
\end{table}
\bpar{Results.}
{
Table~\ref{sm:g-tab} summarizes the extrapolated off-diagonal elements.
For Schwarzschild ($s=-2$, $\ell=m=2$), rows $n\leq4$ were computed against columns $n\leq5$, prograde and retrograde; mirror rows follow by complex conjugation.
At the computed kernels, the largest off-diagonal ratios are between $0.1$ and $6$; after extrapolation, they are $8$ to $13$ orders of magnitude smaller, and zero within their errors (\fig{sm:g-fig-schw}a).
Since these ratios depend on how the $y_\alpha$ and $\lambda_\beta$ are normalized, we also use the normalization-free measure
\begin{align}
      \label{sm:g-chi}
      \chi_{\beta\alpha} = \sqrt{\frac{|I_{\beta\alpha}\,I_{\alpha\beta}|}{|I_{\beta\beta}\,I_{\alpha\alpha}|}} \; ,
\end{align}
which equals $1$ on the diagonal and should vanish off it.
Since $\chi_{\beta\alpha}$ requires both rows $\beta$ and $\alpha$, it covers $n\leq4$ and their mirror modes.
Its largest extrapolated off-diagonal value is $1.3\times10^{-10}$, and its median is $1.2\times10^{-14}$ (\fig{sm:g-fig-schw}b).
A full $n=5$ row would require $2300$-$2500$ digits, and was not attempted.
\par For Kerr ($a=0.9$, $s=-2$, $m=2$, $\ell=2,3$, $n\leq5$, prograde and retrograde), $\mathcal{L}_1$ couples $\xi$ and $x$, and with $y_\alpha=R_\alpha(\xi)X_\alpha(x)$, each element becomes a sum of two products of a regulated radial and a convergent angular integral.
Between $\ell=2$ and $\ell=3$, the angular overlaps are between $8\times10^{-3}$ and $1.2$ times the diagonal ones, so these elements vanish only through a cancellation between the two products, which tests the full Kerr operator (\fig{sm:g-fig}).
For $19$ rows against $24$ columns, the extrapolated off-diagonal ratios are at most $1.2\times10^{-8}$, and between $10^{-18}$ and $10^{-13}$ for $12$ rows.
Repeating the calculation with frequencies rounded to $64$ rather than $128$ digits leaves the diagonal elements unchanged within their errors.
Five rows were not computed because of their cost: the retrograde overtones $(2,3-)$-$(2,5-)$, with far-end $G/S$ of $30$-$170$, and $(3,5-)$; and $(2,4+)$, which lies almost on the superradiant threshold ($\mathrm{Re}\,\omega_\beta - m\Omega_H = 0.003$), so that its horizon end requires $G_0\approx1.4\times10^5$.
}
\begin{figure}[tbp]
      \includegraphics[width=\columnwidth]{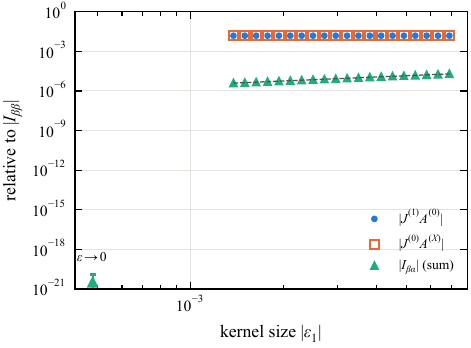}
      \caption{
      Double-sided Gaussian regularization for Kerr ($a=0.9$): the element between row $(2,0+)$ and column $(3,0+)$, relative to the diagonal, against the kernel size, $|\epsilon_1|$.
      The element is a sum of two products of a regulated radial integral, $J$, and a convergent angular integral, $A$ (circles and squares), each $\sim10^{-2}$; these cancel to $\sim2\times10^{-5}$ (triangles), which decreases with $|\epsilon_1|$, as \eqn{sm:g-id} requires.
      Lower left: the extrapolated value, $3\times10^{-21}$, with error $9\times10^{-21}$.
      }
      \label{sm:g-fig}
\end{figure}
\bpar{Implications for numerical data.}
{
Double-sided Gaussian regularization thus recovers \qnm{} orthogonality from real-radius integrals alone, but at a cost set by $G/S$ (\ceqn{sm:g-GS}), which grows rapidly with overtone index, and diverges at the superradiant threshold.
Applied to numerical data, the data themselves must be known to about $G/\ln10$ digits plus the accuracy wanted, and out to large radii ($r\approx3400$ for the Schwarzschild $n=4$ row).
Even with a looser saddle-term tolerance of $10^{-8}$, about $1$, $9$ and $41$ digits cancel for the Schwarzschild $n=0$, $1$ and $2$ modes, so double-precision data suffice for the fundamental mode, are marginal for the first overtone, and are insufficient beyond.
Prograde modes of rapidly rotating holes are cheaper, but retrograde overtones and modes near the superradiant threshold remain out of reach.
This motivates the finite-basis regularization of the main text, whose \qnm{} projections are computed in double precision.
}
\FloatBarrier
\section{Spectral implementation: further details}
\label{sm:spectral}
Here we give the explicit radial and angular operators that enter the matrix elements of \eqn{sm:LS-el}, the band structure of the resulting matrices, and the spectra that underlie the truncation test and the choice of $K$ described in End Matter.
\bpar{Radial and angular operators.}
\begin{figure}[tbp]
      \begin{tabular}{@{}c@{}}
            \includegraphics[width=\columnwidth]{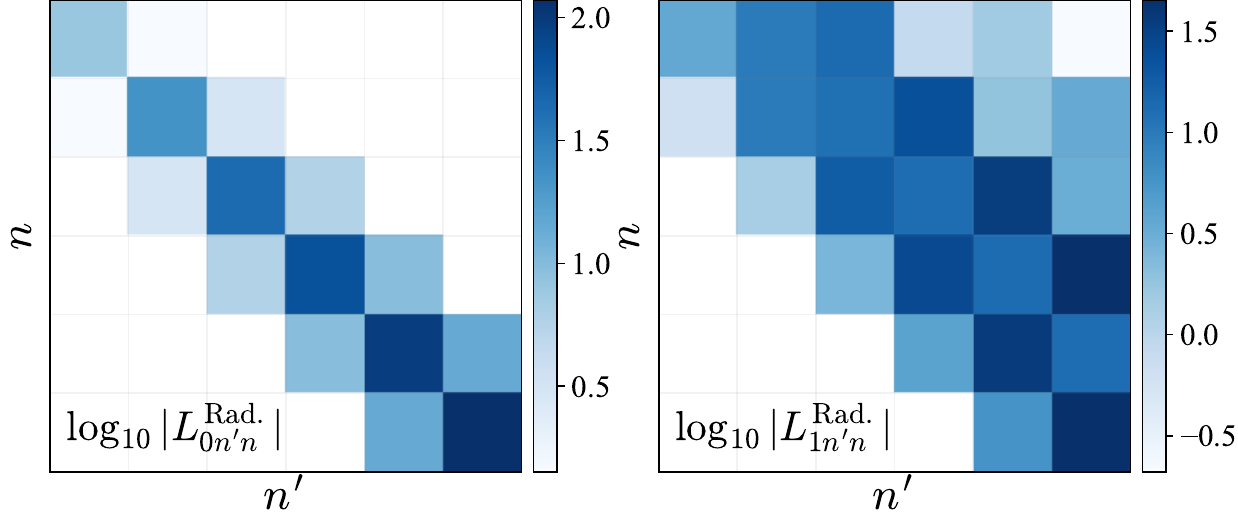}
            \\
            \includegraphics[width=\columnwidth]{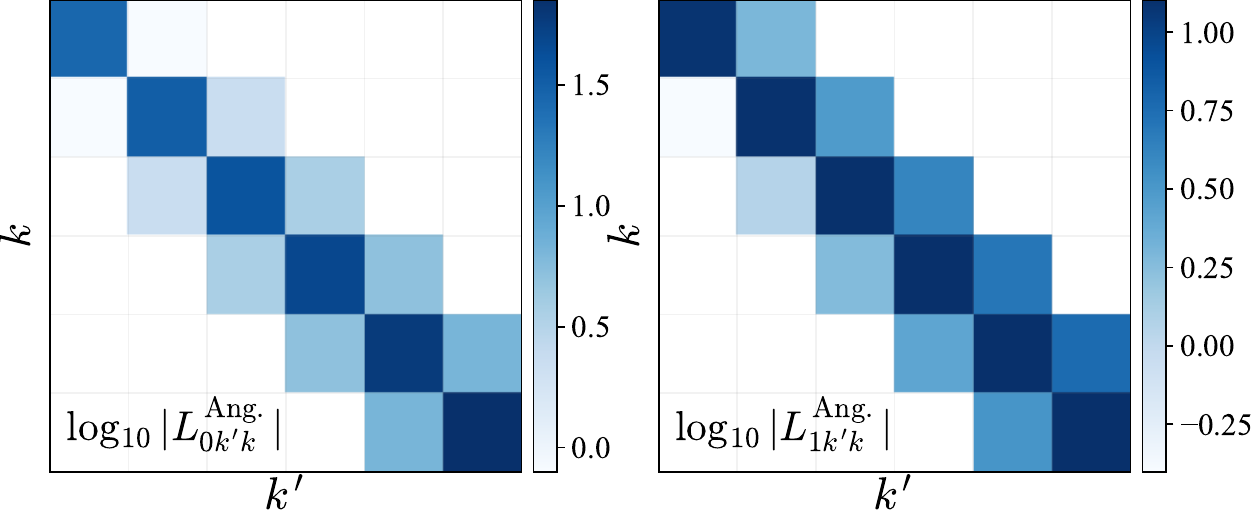}
      \end{tabular}
      \caption{
      Absolute values of the elements of the radial (top) and angular (bottom) matrices of \eqnsa{sm:Lb-mat-xi}{sm:Lb-mat-x}, for $b=0$ (left) and $b=1$ (right), on a $\log_{10}$ color scale.
      Results are for $(s,m)=(-2,2)$, $a=0.7$, $K=0$, and a basis of $N_k=5$ angular ($k\le4$) and $N_n=5$ radial ($n\le4$) polynomials.
      Zero-valued elements are shown in white.
      Both $\mathcal{B}_b$, and $\mathcal{A}_0$, are tridiagonal, while $\mathcal{A}_1$ is upper-triangular with one lower band.
      }
      \label{sm:fig-Lb}
\end{figure}
\begin{figure*}[t]
      \centering
      \raisebox{7.4pt}{\includegraphics[scale=0.62]{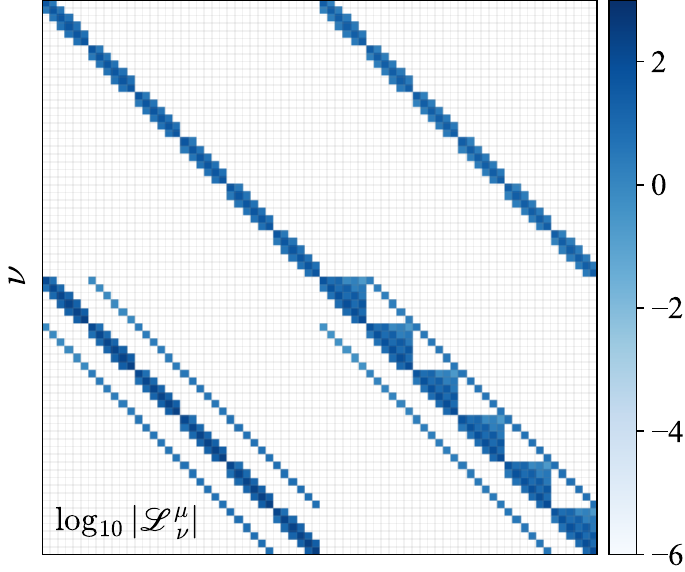}}
      \hspace{1.5em}
      \includegraphics[scale=0.62]{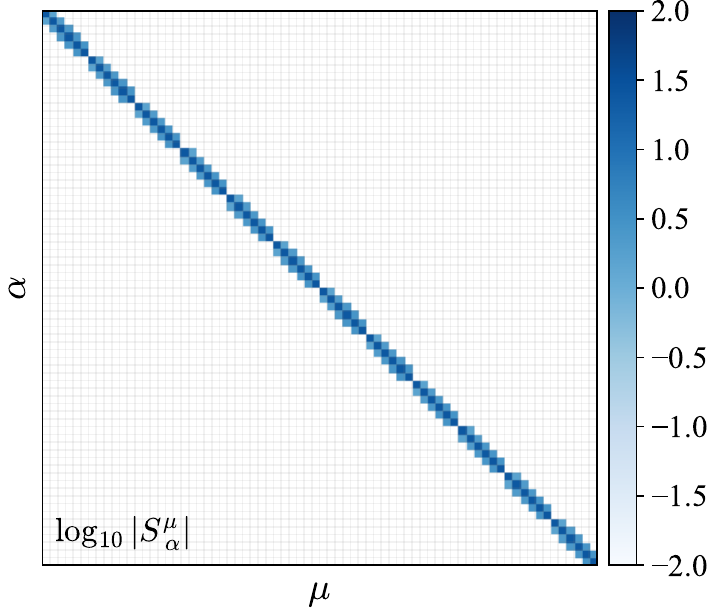}
      \caption{
      Absolute values of the elements of $\mathscr{L}^{\mu}_{\;\nu}$ (left) and $S^{\mu}_{\;\nu}$ (right) in \eqn{e15}, assembled from the matrices of \fig{sm:fig-Lb} via \eqn{sm:LS-el}, on a $\log_{10}$ color scale.
      Results are for the same case as in \fig{sm:fig-Lb}: $(s,m)=(-2,2)$, $a=0.7$, $K=0$, and a basis of $N_k=5$ angular ($k\le4$) and $N_n=5$ radial ($n\le4$) polynomials.
      Zero-valued elements are shown in white.
      In each panel, the left (right) half of the columns corresponds to $p=0$ ($p=1$), and the upper (lower) half of the rows corresponds to $p'=0$ ($p'=1$).
      In the left panel, the $p=0$ columns show a tridiagonal main band with parallel bands offset by $\pm N_n$, and the $p=1$ columns show the upper-triangular blocks of $\mathcal{A}_1$.
      }
      \label{sm:fig-LS}
\end{figure*}
\begin{figure*}[t]
      \includegraphics[scale=0.5003]{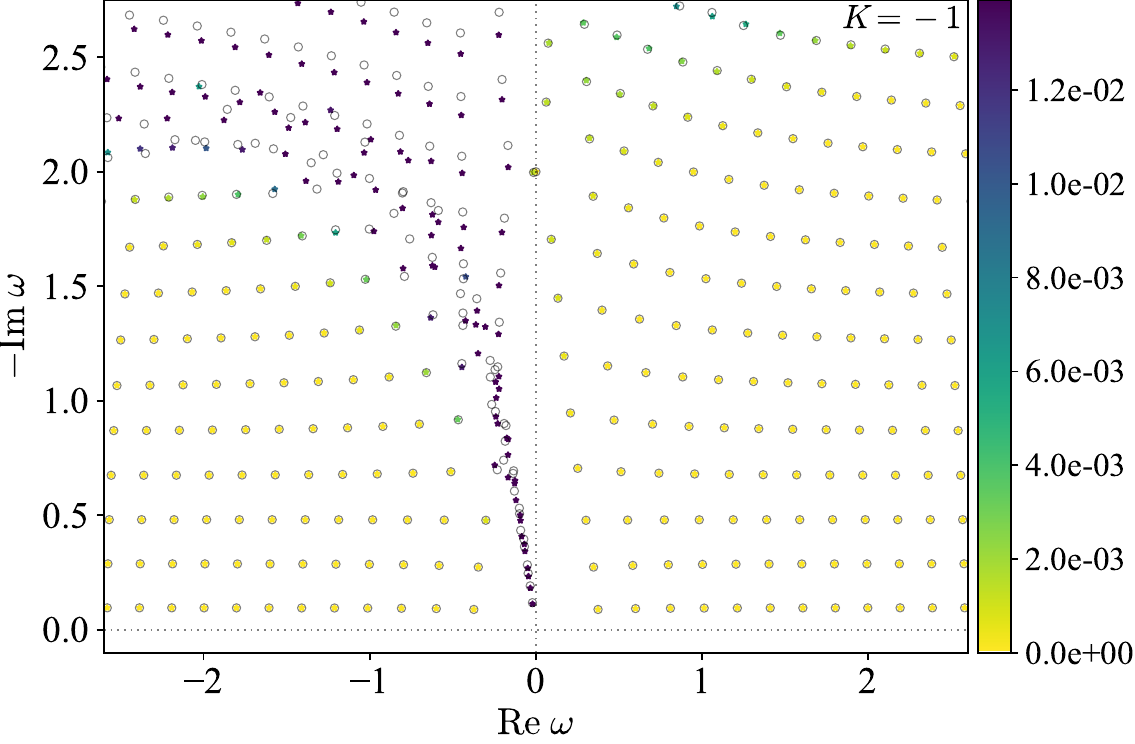}
      \hfill
      \includegraphics[scale=0.491]{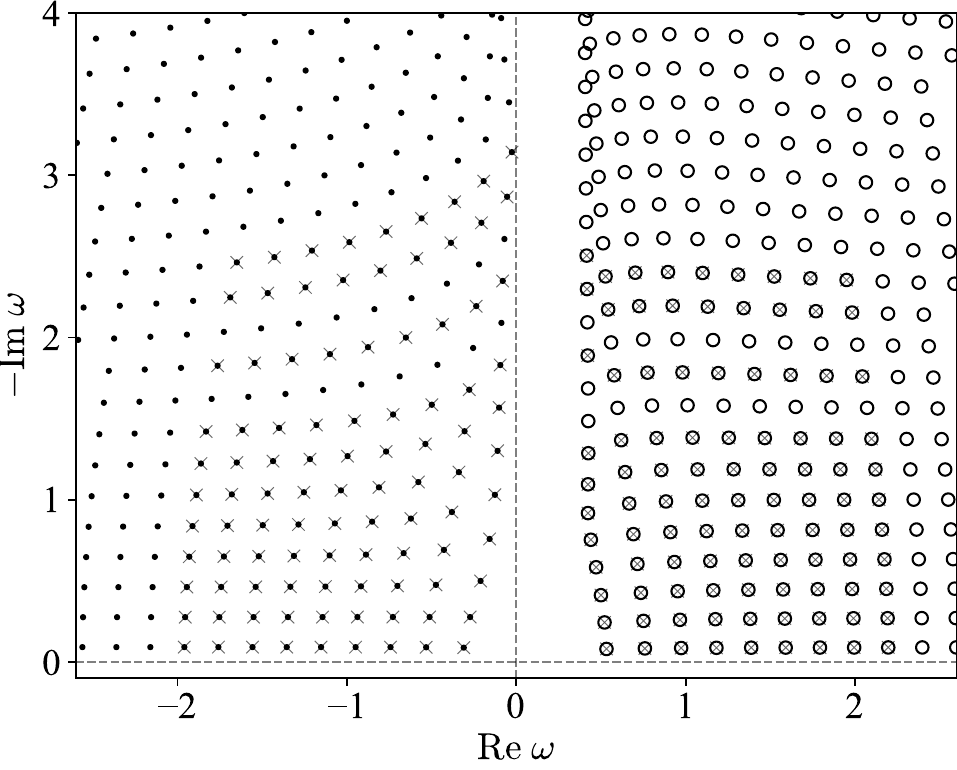}
      \caption{
      Left: truncation test for Schwarzschild with $(s,m)=(-2,2)$, $K=-1$, and $N_k=13$ angular and $N_n=24$ radial polynomials, at $64$ digits of precision.
      Filled markers are eigenvalues, $\omega$, of \eqn{e15}; open circles are the eigenvalues of the truncation with $N_k-1$ and $N_n-1$ polynomials.
      Colors give the relative residual, $|\omega'-\omega|/|\omega|$, where $\omega'$ is the nearest eigenvalue of the smaller truncation; residuals above the top of the color scale are shown in its darkest color.
      \qnm{s} have the smallest residuals (yellow), while eigenvalues along the branch cut and the most strongly damped eigenvalues have the largest.
      Right: prograde (circles) and retrograde (dots) Kerr \qnm{} frequencies with $(s,m)=(-2,2)$ and $a=0.7$, computed with a basis of $N_k=24$ angular and $N_n=32$ radial polynomials, at 64 digits of precision.
      Crosses mark the corresponding frequencies computed with Leaver's method~\cite{leaver85}.
      }
      \label{sm:fig-kerr-trunc}
\end{figure*}
With $\mathcal{L}_b$ defined in \eqn{sm:Lab-sep} of End Matter, and by \eqn{sm:L}, $\mathcal{L}_b$ has no mixed derivatives, and so it is the sum of an operator acting only on $\xi$ and an operator acting only on $x$,
\begin{subequations}
\label{sm:Lb-sep}
\begin{align}
      \label{sm:Lb-sum}
      \mathcal{L}_b \; &= \; \mathcal{L}^{(\xi)}_b + \mathcal{L}^{(x)}_b \; , \;\; \text{where}
      \\
      \label{sm:Lb-xi}
      \mathcal{L}^{(\xi)}_b \; &= \; e_{b0} \big[ \, \xi(1-\xi)^2\,\partial_\xi^2 - c_1\,\xi
      \\ \nonumber
      &\quad\quad + \big( c_2(1-\xi) + c_3(1-\xi)^2 \big)\,\partial_\xi \, \big]
      \\ \nonumber
      &\quad + e_{b1} \big[ - c_8\,\xi
      \\ \nonumber
      &\quad\quad + \big( c_{10} + c_{11}(1-\xi) + c_{12}(1-\xi)^2 \big)\,\partial_\xi \, \big] \; ,
      \\
      \label{sm:Lb-x}
      \mathcal{L}^{(x)}_b \; &= \; e_{b0} \big[ \, x(1-x)\,\partial_x^2 + c_0 + c_1
      \\ \nonumber
      &\quad\quad + (c_4 + c_5 x)\,\partial_x \, \big]
      \\ \nonumber
      &\quad + e_{b1} \big[ \, c_9\,x(1-x)\,\partial_x + c_7\,x + c_6 + c_8 \big] \; .
\end{align}
\end{subequations}
In \eqn{sm:Lb-sep}, the zeroth-order terms of \eqn{sm:L} have been distributed such that the $\xi$-dependent parts of $c_1(1-\xi)$ and $c_8(1-\xi)$ are in $\mathcal{L}^{(\xi)}_b$, while all constants, and the $c_7\,x$ term, are in $\mathcal{L}^{(x)}_b$.
This choice is a convention and does not change $\mathcal{L}_b$.
For $b=0$, $\lambda^{(\xi)}_0$ and $\lambda^{(x)}_0$ of \eqn{e11} are the \SL{} weights of $\mathcal{L}^{(\xi)}_0$ and $\mathcal{L}^{(x)}_0$, respectively.
\par The radial and angular matrices of \eqn{sm:Lb-mat} are computed exactly from the monomial moments of $\lambda^{(\xi)}_0$ and $\lambda^{(x)}_0$, by applying \eqn{sm:Lb-sep} to the coefficients of $P_n$ and $J_k$.
In \eqn{sm:L-el}, the first term is the $\sigma$ term of \eqn{sm:Lab-sep}, and the Kronecker deltas arise because $\mathcal{L}^{(\xi)}_p$ leaves $J_k$ unchanged, and $\mathcal{L}^{(x)}_p$ leaves $P_n$ unchanged.
\begin{figure}[tbp]
      \includegraphics[width=\columnwidth]{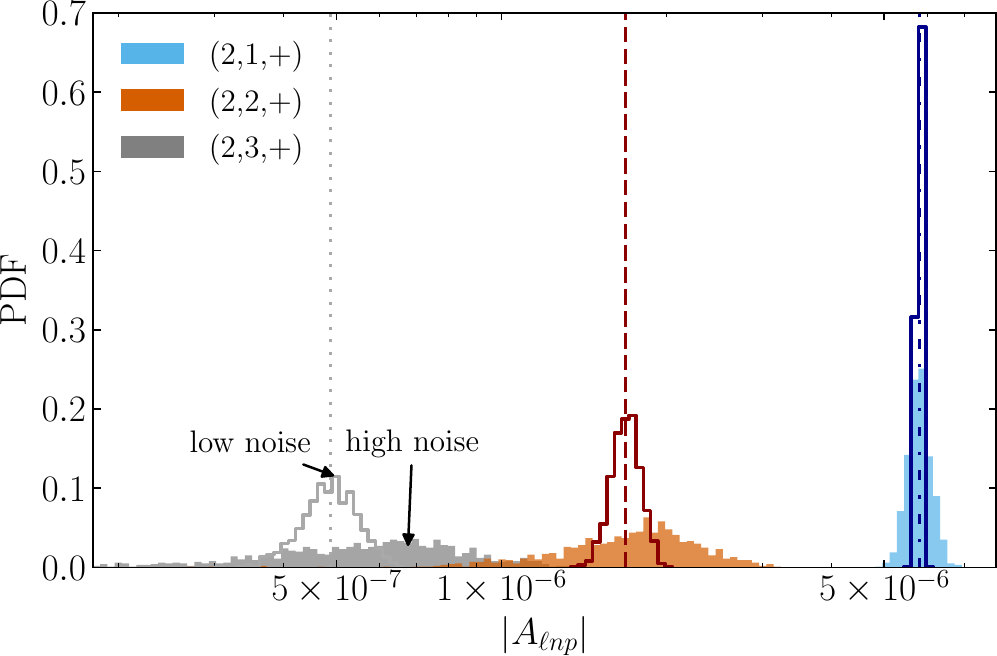}
      \caption{
      As the left panel of \fig{fig2}, for prograde $\ell=2$ overtones injected at $A_{2n+}=2\times10^{-5}r^n$, where $r=0.29$ is the first-overtone-to-fundamental ratio for a quasicircular, equal-mass merger~\cite{London:2014cma}, with $\sigma_{(N)}=2\times10^{-7}$ ($4\times10^{-8}$) for filled (unfilled) histograms, and $N=16$; the injected fundamental is not shown.
      At high noise, $|A_{2 3 +}|$ is comparable to noise, and is unresolved.
      Reducing the noise narrows each distribution about its injected value.
      }
      \label{sm:fig-ot}
\end{figure}
\bpar{Band structure.}
The band structures of \eqnsa{sm:Lb-mat}{sm:LS-el} follow from polynomial degree and symmetry.
Multiplication by $\xi$, $\mathcal{L}^{(\xi)}_b$ and $\mathcal{L}^{(x)}_b$ each raise polynomial degree by at most one, so by orthogonality, $\mathcal{X}^{n'}_{\;n}$, $\mathcal{A}_{b}{}^{n'}_{\;n}$ and $\mathcal{B}_{b}{}^{k'}_{\;k}$ vanish for $n'>n+1$ and $k'>k+1$; that is, each has at most one band below the main diagonal.
Elements above the first super-diagonal also vanish when the operator is formally symmetric under the relevant weight.
This is the case for multiplication by $\xi$, so $\mathcal{X}^{n'}_{\;n}$ is tridiagonal (\textit{i.e.} the three-term recurrence of $P_n$).
It is also the case for $\mathcal{L}^{(\xi)}_0$ and $\mathcal{L}^{(x)}_0$, whose \SL{} weights are used, so $\mathcal{A}_{0}{}^{n'}_{\;n}$ and $\mathcal{B}_{0}{}^{k'}_{\;k}$ are tridiagonal~\cite{London:2023aeo}.
$\mathcal{B}_{1}{}^{k'}_{\;k}$ is also tridiagonal, because $\mathcal{L}^{(x)}_1$ differs from a multiple of $\mathcal{L}^{(x)}_0$ only by terms proportional to $x(1-x)\,\partial_x$ and $x$, whose adjoints under $\lambda^{(x)}_0$ also raise polynomial degree by at most one.
In contrast, $\lambda^{(\xi)}_0$ is not a \SL{} weight for $\mathcal{L}^{(\xi)}_1$, and the adjoint of $\mathcal{L}^{(\xi)}_1$ under $\lambda^{(\xi)}_0$ has coefficients that are rational, not polynomial, in $\xi$.
Thus $\mathcal{A}_{1}{}^{n'}_{\;n}$ is upper-triangular with one lower band.
These structures are shown in \fig{sm:fig-Lb}.
\par In \eqn{e15}, $(k,n,p)$ is flattened into a single index, with $p$ varying slowest and $n$ fastest,
\begin{align}
      \label{sm:flat}
      \nu \; = \; (p\,N_k + k)\,N_n + n \; ,
\end{align}
where $N_k$ and $N_n$ are the numbers of angular and radial polynomials.
Consequently, terms proportional to $\delta^{k'}_{k}$ in \eqn{sm:LS-el} ($\Sigma$ and $\mathcal{A}$) populate $N_n \times N_n$ blocks along the diagonal of each $(p',p)$ block, while terms proportional to $\delta^{n'}_{n}$ ($\mathcal{B}$) populate diagonals offset by $0$ and $\pm N_n$.
Further, by \eqn{sm:L-el}, each $(p',p)$ block of $\mathscr{L}^{\mu}_{\;\nu}$ is a combination of $\Sigma$ and of $\mathcal{A}_p$ and $\mathcal{B}_p$, weighted by the dual basis components $e^{p'}_0$ and $e^{p'}_1$, so the band structure of each block is set by its column, $p$.
For $p=0$, $\mathscr{L}^{\mu}_{\;\nu}$ is therefore tridiagonal in $k$ and $n$: in matrix form, a main diagonal accompanied by parallel bands offset by $\pm 1$ and $\pm N_n$.
For $p=1$, the diagonal $k$ blocks inherit the upper-triangular form of $\mathcal{A}_1$, while the $\pm N_n$ bands remain.
By \eqn{sm:S-el}, $S^{\mu}_{\;\nu}$ is diagonal in $p$ and $k$, and tridiagonal in $n$, for both $p=0$ and $p=1$.
These structures are shown in \fig{sm:fig-LS}.
The resulting \qnm{} spectrum for $a=0.7$ is shown in the right panel of \fig{sm:fig-kerr-trunc}, where it is compared with that obtained using Leaver's method~\cite{leaver85}.
Combining the spectra of the complex-conjugate pair of bases with $e_{01}=-4.0001\mp3.1\,i$, and matching each of $198$ frequencies computed with Leaver's method to its nearest eigenvalue, yields $198$ distinct matches, with a median relative difference of $1.7\times10^{-7}$, and a maximum of $5.1\times10^{-4}$.
No initial guesses for the \qnm{} frequencies are needed to solve \eqn{e15}.
\begin{figure*}[t]
      \begin{tabular}{ccc}
            \includegraphics[width=0.31\textwidth]{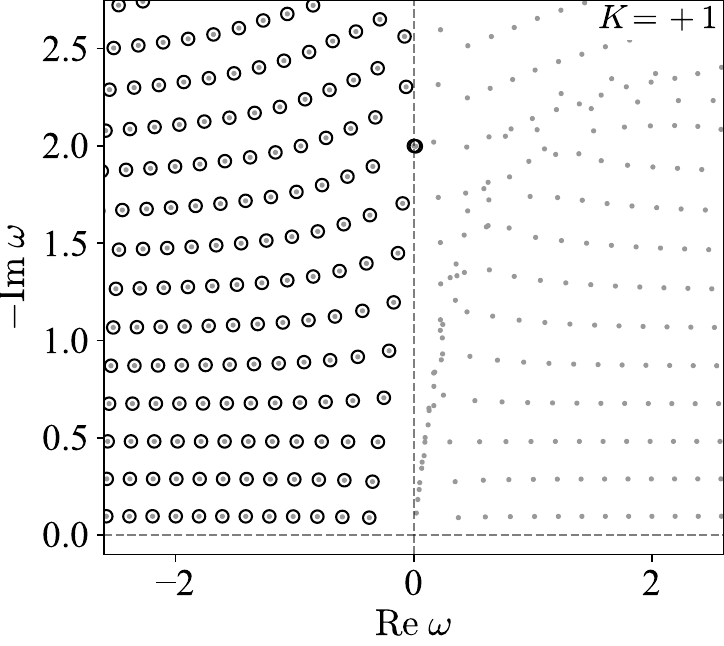}
            &
            \includegraphics[width=0.31\textwidth]{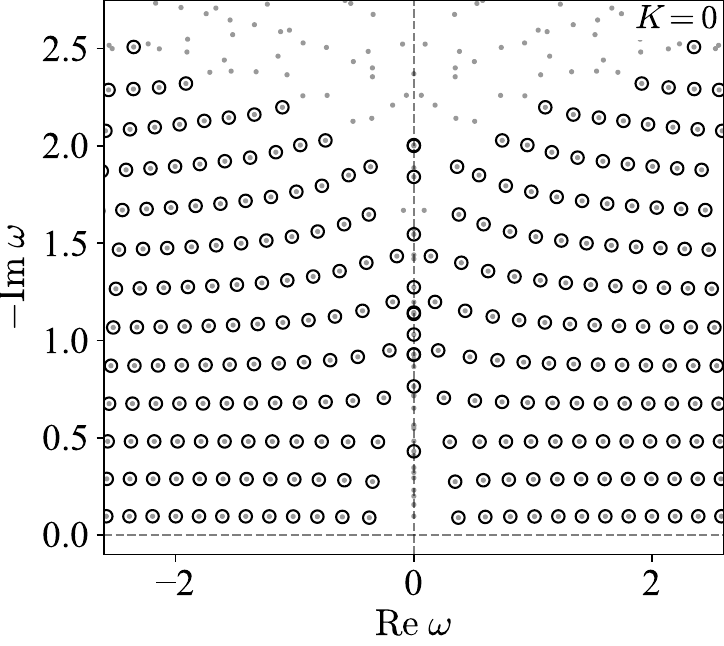}
            &
            \includegraphics[width=0.31\textwidth]{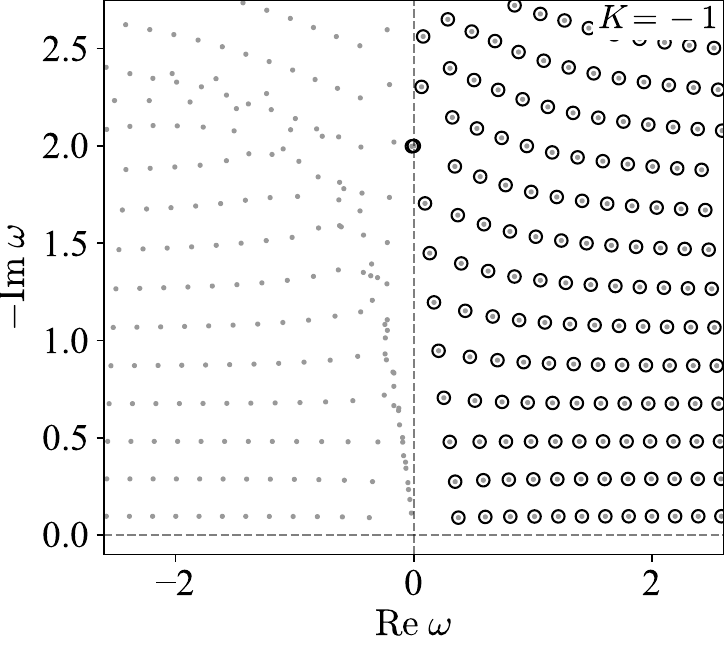}
      \end{tabular}
      \caption{
      Eigenvalues of \eqn{e15} for Schwarzschild with $(s,m)=(-2,2)$, $N_k=13$ and $N_n=24$, at $64$ digits of precision, for $K=+1$ (left), $0$ (center) and $-1$ (right).
      All eigenvalues are shown in grey; those passing the truncation test are shown as black circles.
      }
      \label{sm:fig-K}
\end{figure*}
\bpar{Truncation test and the choice of $K$.}
The left panel of \fig{sm:fig-kerr-trunc} shows the residuals of the truncation test (End Matter) for Schwarzschild with $(s,m)=(-2,2)$, $K=-1$, $N_k=13$ and $N_n=24$.
The prograde \qnm{s} have residuals far smaller than those of the eigenvalues that discretize the branch cut, and of the most strongly damped eigenvalues.
\par \Fig{sm:fig-K} shows the eigenvalues that pass the truncation test for $K\in\{+1,0,-1\}$.
For $K=0$, the discretized branch cut lies along the negative imaginary axis, and several of its eigenvalues pass the truncation test, although Schwarzschild has no \qnm{s} there other than the algebraically special one~\cite{MaassenvandenBrink:2003as}.
For $K=+1$ ($K=-1$), the branch cut is moved into the right (left) half of the complex frequency plane, leaving the retrograde (prograde) \qnm{s}, and the region just behind the negative imaginary axis, free of spurious eigenvalues.
The truncation test alone is therefore not sufficient, and we combine the two spectra as described in End Matter.
\section{Injection-recovery experiments: configurations and results}
\label{sm:injection}
Here we give the configurations of the injection-recovery experiments shown in the left panel of \fig{fig2} and in \fig{sm:fig-ot}, and tabulate their results; the mock data, noise model, \snr{} and projection are described in End Matter.
We consider two families of configurations.
The first tests the fundamental modes of different multipoles, including both prograde and retrograde branches.
The second tests the prograde $\ell=2$ overtones.
Each family is analyzed at a high and a low noise level, giving four setups in total.
Throughout, we use units $M=1$, spin $a=0.7$, and $m=2$, and label the modes by $(\ell,n,\pm)$, where $\pm$ denotes the prograde/retrograde branch.
\par The multipole configurations contain the $(2,0,+)$, $(2,0,-)$, $(3,0,+)$, and $(4,0,+)$ modes, with amplitudes $3.0\times 10^{-6}$, $1.5\times 10^{-6}$, $7.5\times 10^{-7}$, and $8\times 10^{-8}$, respectively.
These amplitudes are not intended to represent a physical merger.
The first three are spaced logarithmically and sufficiently close together to make the effect of the noise directly visible.
The noise levels are $7\times 10^{-6}$ and $1.4\times 10^{-6}$ for the high- and low-noise setups, respectively.
The overtone configurations contain the $(2,n,+)$ modes with $n=0,\dots,3$.
\par The fundamental mode has amplitude $A_{20+}=2\times 10^{-5}$, and the overtone amplitudes follow
\begin{equation}
A_{2n+}=A_{20+}\, r^{n}, \qquad r=0.29 .
\end{equation}
Here $r$ is the ratio between the first overtone and the fundamental amplitudes of a quasicircular, equal-mass binary black hole merger~\cite{London:2014cma}, which we extrapolate to the higher overtones.
The noise levels are $2\times 10^{-7}$ and $4\times 10^{-8}$ for the high- and low-noise setups, respectively.
\par We now turn our attention directly to the left panel of \fig{fig2} and to \fig{sm:fig-ot}. The recovery of a QNM depends primarily on its amplitude relative to the noise, and it improves as the noise is reduced.
In all setups, modes well above the noise floor are recovered reliably, and lowering the noise narrows each distribution around its injected value.
In the high-overtone configuration, the $(2,3,+)$ mode has a \snr{} of order unity and is not well recovered (\fig{sm:fig-ot}).
Defining the \snr{} as a ratio of amplitudes, as in \eqn{eq:snr}, is one of the conventions found in the literature~\cite{Schroeder1999}; often, it is defined as the square of this quantity.
Note that \eqn{eq:snr} is a per-grid-point \snr{}, and so differs from the matched-filter \snr{} of gravitational-wave data analysis, which accumulates over all samples.
As noted in End Matter, modes with $\mathrm{SNR}<1$ can still be recovered, as is the case for $(2,0,+)$ in the high-noise multipole setup (Table~\ref{sm:tab-multipoles}).
The $(4,0,+)$ mode lies deep below the noise floor in both multipole setups.
It is not well recovered, showing systematic offsets and large error bars, and is therefore not shown in \fig{fig2}.
Overall, the overtones appear more sensitive to noise than the fundamental multipoles.
All details regarding the left panel of \fig{fig2} and \fig{sm:fig-ot} can be found in Table \ref{sm:tab-multipoles} and Table \ref{sm:tab-overtones}.
\FloatBarrier
\onecolumngrid
\medskip
\begingroup
\makeatletter\def\@captype{table}\makeatother
\caption{Injected and recovered QNM content for the multipole configurations in the left panel of Fig.~\ref{fig2}.
Recovered values are means over $10^3$ noise realizations, with the standard error of the mean.
\snr{}$^*$ is the expected \snr{} of each mode if it were the only mode present, as defined in \eqn{eq:snr}.}
\label{sm:tab-multipoles}
\begin{ruledtabular}
\begin{tabular}{lcccc}
 & $(2,0,+)$ & $(2,0,-)$ & $(3,0,+)$ & $(4,0,+)$ \\
\hline
Injected $|A_{\ell np}|/10^{-6}$ & $3.0$ & $1.5$ & $0.75$ & $0.08$ \\
\hline
\multicolumn{5}{l}{\textit{High noise}, $\sigma_{(N)} = 7\times10^{-6}$} \\
\snr{}$^*$ & $0.429$ & $0.214$ & $0.107$ & $0.011$ \\
Injected $\arg A_{\ell np}$ & $2.346$ & $2.0675$ & $2.206$ & $-1.939$ \\
Recovered $\langle|A_{\ell np}|\rangle/10^{-6}$ & $2.994\pm0.0036$ & $1.497\pm0.0024$ & $0.765\pm0.0056$ & $0.575\pm0.0092$ \\
Recovered $\langle\arg A_{\ell np}\rangle$ & $2.347\pm0.0012$ & $2.067\pm0.0016$ & $2.212\pm0.0082$ & $-0.301\pm0.0573$ \\
\hline
\multicolumn{5}{l}{\textit{Low noise}, $\sigma_{(N)} = 1.4\times 10^{-6}$} \\
\snr{}$^*$ & $2.143$ & $1.071$ & $0.536$ & $0.057$ \\
Injected $\arg A_{\ell np}$ & $0.477$ & $-3.130$ & $-2.065$ & $-1.966$ \\
Recovered $\langle|A_{\ell np}|\rangle/10^{-6}$ & $3.001\pm0.0007$ & $1.499\pm0.0005$ & $0.751\pm0.0011$ & $0.134\pm0.0021$ \\
Recovered $\langle\arg A_{\ell np}\rangle$ & $0.477\pm0.0002$ & $-2.351\pm0.0653$ & $-2.064\pm0.0015$ & $-1.034\pm0.0534$ \\
\end{tabular}
\end{ruledtabular}
\bigskip
\caption{As Table~\ref{sm:tab-multipoles}, for the overtone configurations in Fig.~\ref{sm:fig-ot}.}
\label{sm:tab-overtones}
\begin{ruledtabular}
\begin{tabular}{lcccc}
 & $(2,0,+)$ & $(2,1,+)$ & $(2,2,+)$ & $(2,3,+)$ \\
\hline
Injected $|A_{\ell np}|/10^{-6}$ & $20$ & $5.8$ & $1.682$ & $0.488$ \\
\hline
\multicolumn{5}{l}{\textit{High noise}, $\sigma_{(N)} = 2\times10^{-7}$} \\
\snr{}$^*$ & $100.0$ & $29.0$ & $8.4$ & $2.4$ \\
Injected $\arg A_{\ell np}$ & $0.862$ & $2.083$ & $-2.643$ & $-0.829$ \\
Recovered $\langle|A_{\ell np}|\rangle/10^{-6}$ & $19.999\pm0.0021$ & $5.800\pm0.0091$ & $1.762\pm0.0151$ & $0.591\pm0.0076$ \\
Recovered $\langle\arg A_{\ell np}\rangle$ & $0.862\pm0.0001$ & $2.082\pm0.0016$ & $-2.380\pm0.0372$ & $-0.799\pm0.0228$ \\
\hline
\multicolumn{5}{l}{\textit{Low noise}, $\sigma_{(N)} = 4\times10^{-8}$} \\
\snr{}$^*$ & $500.0$ & $145.0$ & $42.1$ & $12.2$ \\
Injected $\arg A_{\ell np}$ & $-2.974$ & $0.026$ & $1.386$ & $0.096$ \\
Recovered $\langle|A_{\ell np}|\rangle/10^{-6}$ & $20.000\pm0.0004$ & $5.799\pm0.0018$ & $1.690\pm0.0032$ & $0.488\pm0.0018$ \\
Recovered $\langle\arg A_{\ell np}\rangle$ & $-2.974\pm{<}10^{-4}$ & $0.025\pm0.0003$ & $1.385\pm0.0018$ & $0.092\pm0.0038$ \\
\end{tabular}
\end{ruledtabular}
\endgroup